\documentclass{article}
\IfFileExists{PRIMEarxiv.sty}{\usepackage{PRIMEarxiv}}{\usepackage[letterpaper,margin=0.90in,headheight=14pt]{geometry}\usepackage{lmodern}}
\IfFileExists{PRIMEarxiv.sty}{}{}
\providecommand{\keywords}[1]{\par\medskip\noindent\textbf{Keywords:} \begingroup\def\and{\unskip\space$\cdot$\space}#1\endgroup\par}
\usepackage[utf8]{inputenc}
\usepackage[T1]{fontenc}
\usepackage{microtype}
\usepackage{amsmath,amssymb,amsfonts,amsthm}
\usepackage{mathtools}
\usepackage{graphicx,xcolor}
\usepackage{url}
\usepackage{adjustbox}
\usepackage{booktabs,tabularx,multirow,array}
\usepackage{tikz}
\usetikzlibrary{arrows.meta,positioning,patterns,calc,fit,backgrounds,shapes.geometric}
\usepackage{pgfplots}
\pgfplotsset{compat=1.18}
\usepgfplotslibrary{groupplots}
\pgfplotsset{paperplot/.style={axis line style={black!45},tick style={black!45},grid=major,grid style={black!10},
  tick label style={font=\sffamily\scriptsize,/pgf/number format/assume math mode=true},
  legend cell align=left,label style={font=\sffamily\scriptsize},title style={font=\sffamily\footnotesize\bfseries},
  legend style={font=\sffamily\scriptsize,draw=none,fill=white,fill opacity=0.85,text opacity=1},every axis plot/.append style={line width=1.1pt,mark size=2.2pt}}}
\usepackage{enumitem}
\newcommand{\tablenote}[1]{\par\vspace{3pt}\begin{minipage}{\linewidth}\footnotesize\emph{Note.} #1\end{minipage}}
\definecolor{funcC}{HTML}{0072B2}\definecolor{funcF}{HTML}{E5EFF7}
\definecolor{archC}{HTML}{00876C}\definecolor{archF}{HTML}{E2F2EC}
\definecolor{lowC}{HTML}{B86E00}\definecolor{lowF}{HTML}{FCEFDC}
\definecolor{verC}{HTML}{9A4A86}\definecolor{verF}{HTML}{F4E7F0}
\definecolor{failC}{HTML}{D55E00}\definecolor{failF}{HTML}{FBE6DA}
\definecolor{arrowC}{HTML}{3A3F45}
\tikzset{
  every node/.append style={font=\sffamily\scriptsize},
  nohyph/.style={execute at begin node={\hyphenpenalty=10000\exhyphenpenalty=10000\relax}},
  box/.style={draw,rectangle,rounded corners=1.6pt,line width=0.7pt,inner xsep=4pt,inner ysep=3.5pt,align=center,fill=white,nohyph},
  sem/.style={box,draw=funcC,fill=funcF},
  arch/.style={box,draw=archC,fill=archF},
  phys/.style={box,draw=lowC,fill=lowF,double,double distance=0.8pt},
  stage/.style={box,draw=arrowC,line width=1.1pt},
  contract/.style={box,draw=verC,fill=verF},
  derived/.style={box,draw=failC,fill=failF,dashed},
  evidence/.style={box,draw=black!55,fill=black!3,dotted,line width=0.9pt},
  container/.style={draw=arrowC,line width=0.8pt,rounded corners=3pt,fill=black!2,inner sep=7pt},
  flow/.style={-{Stealth[length=2.1mm,width=1.6mm]},line width=0.75pt,draw=arrowC},
  rejflow/.style={flow,draw=failC},
  meta/.style={-{Stealth[length=1.7mm,width=1.3mm]},line width=0.55pt,densely dashed,draw=black!50},
  ttl/.style={font=\sffamily\footnotesize\bfseries},
  plabel/.style={font=\sffamily\small\bfseries,anchor=north west,inner sep=0pt},
  note/.style={font=\sffamily\scriptsize\itshape,text=black!70,align=center,nohyph},
  elab/.style={font=\sffamily\scriptsize\itshape,text=black!75,inner sep=1.5pt,align=center,fill=white},
  divider/.style={black!35,line width=0.5pt}
}
\newcommand{\ft}[1]{{\footnotesize\bfseries #1}}

\newcommand{\cert}{\mathsf{certified}}
\newcommand{\reject}{\mathsf{rejected}}
\newcommand{\unknown}{\mathsf{uncertified}}
\newcommand{\src}{\mathsf{src}}
\newcommand{\HLS}{\mathsf{HLS}}

\ifdefined\proposition\else\newtheorem{proposition}{Proposition}\fi
\setlist[itemize]{nosep,leftmargin=1.3em}
\providecommand{\plotscale}{1}
\newenvironment{fitbox}{\begin{adjustbox}{max width=\linewidth}}{\end{adjustbox}}
\newcommand{\fpgaiTitle}{FPGAI: Executable Tensor Contracts for Architecture-Aware FPGA Compilation, Separating Source Conformance from Hardware Realization}

\usepackage[section]{placeins} 
\usepackage[unicode,hidelinks]{hyperref}
\usepackage{xurl}
\hypersetup{
  pdftitle={FPGAI: Executable Tensor Contracts for Architecture-Aware FPGA Compilation, Separating Source Conformance from Hardware Realization},
  pdfauthor={Umut Can Altin; Marcel van Gerven},
  pdfsubject={Architecture mapping, executable source contracts, and FPGA neural network compilation}
}
\usepackage{fancyhdr}
\usepackage{caption}
\providecommand{\Description}[2][]{} 
\let\fpgaiOrigParagraph\paragraph
\renewcommand{\paragraph}[1]{\fpgaiOrigParagraph{#1.}}
\title{\fpgaiTitle}
\author{%
{\normalfont\large Umut Can Alt\i{}n and Marcel van Gerven} \\[4pt]
{\normalfont\normalsize Department of Machine Learning and Neural Computing} \\
{\normalfont\normalsize Donders Institute for Brain, Cognition and Behaviour} \\
{\normalfont\normalsize Radboud University, Nijmegen, the Netherlands} \\[4pt]
{\normalfont\small\texttt{umut.altin@donders.ru.nl}} \\
{\normalfont\small\texttt{marcel.vangerven@donders.ru.nl}}%
}
\date{}
\begin{document}
\maketitle
\begin{abstract}
Mapping neural networks to field-programmable gate arrays (FPGAs) changes not only where computations execute, but also when intermediate values become available and how long they must be stored. This matters most when a tensor is shared by operators with different hardware mappings. We present FPGAI, an architecture-aware compiler that attaches executable contracts for tensor production, consumer access, and source memory lifetime to each operator's spatial and temporal mapping. Architectural choices are refined into generated C++ with observable memory operations, while the functional operator graph is preserved. We evaluate the contracts with an independent finite event interpreter, exact storage allocation references, and faults injected into generated programs. The source checks detected all 216 injected memory and arithmetic faults, and contract-preserving reuse reduced scratch allocation by a median of 50\% across 54 executed fanout configurations. High-level synthesis reveals a less direct relation: 47 of 57 eligible one-factor memory contrasts left the estimated block memory unchanged, and in two timing-eligible network pairs, independently selected operator mappings increased estimated worst-case cycles by factors of 1.46 and 2.30. A policy-independent interface certifies architecture edits conservatively, but certifying complete candidate catalogs cost more than demand-driven caching. These results separate architecture intent, source conformance, and hardware realization.

\end{abstract}

\keywords{FPGA compiler \and intermediate representation \and neural network acceleration \and spatial and temporal mapping \and source verification \and tensor lifetimes \and high-level synthesis \and research software}


\section{Introduction}
\label{sec:introduction}

The increasing computational demands of artificial intelligence, particularly deep neural networks, have created a need for hardware implementations that can meet stringent requirements on latency, throughput, energy consumption, and computational resources. These requirements are especially important in applications such as robotics, autonomous systems, and real-time image processing, where computational performance directly affects the ability to deploy AI models. Field-programmable gate arrays (FPGAs) provide a reconfigurable computing platform in which numerical precision, computational parallelism, and memory organization can be adapted to the characteristics of individual neural networks \cite{finn2017,finnr2018,hls4ml2018}. However, obtaining an efficient FPGA implementation requires selecting suitable hardware architectures for the operations within a network. These decisions are often complex and require considerable hardware expertise. An important aim of FPGA compilation is therefore to automate the translation of AI models into hardware implementations while retaining control over their architectural organization and preserving the intended computation.

A central challenge in this process is that a neural network describes the mathematical operations to be performed and the dependencies between them, but does not specify how those operations should be distributed across hardware resources or executed over time. Different operators may benefit from different levels of parallelism, pipelining, numerical precision, and memory organization. These architectural choices also influence when intermediate values become available and how long they must remain stored. This becomes particularly important when a tensor produced by one operator is consumed by several operators with different hardware mappings. A generated implementation may produce correct numerical outputs for the tested inputs while violating the intended execution order or overwriting intermediate values before their final consumption. Consequently, preserving the mathematical behavior of a network is not sufficient to establish that its generated implementation conforms to the selected architecture.

Existing compilation frameworks provide mechanisms for scheduling computations, expressing parallelism, managing data movement, and generating specialized hardware implementations \cite{halide2013,tvm2018,heterocl2019,spatial2018,scalehls2022,hida2024}. Frameworks such as FINN and hls4ml have also demonstrated the benefits of tailoring FPGA architectures to neural network workloads \cite{finn2017,finnr2018,hls4ml2018,hls4mlcnn2021}. More recent approaches investigate modular accelerator composition and the correctness of scheduling and dataflow transformations \cite{allo2024,filament2023,codo2026}. These developments motivate a closer connection between architectural decisions and the behavior of generated implementations. In particular, when operators are mapped independently, the resulting implementation must respect not only the dependencies of the original network but also the data production, consumption, and storage requirements associated with the selected mappings.

We introduce FPGAI, an architecture-aware FPGA compiler for artificial intelligence models. FPGAI translates neural networks into hardware-oriented source code while allowing architectural decisions to be specified and resolved at the operator level. These decisions include numerical precision, tiling, computational parallelism, processing-element organization, SIMD execution, serialization, and pipelining. The compiler preserves the functional meaning of the network while associating each operator with an explicit spatial and temporal architecture mapping. To examine whether the generated source respects these mappings, FPGAI introduces executable tensor contracts that describe the conditions under which intermediate values are produced, consumed, and retained in memory. These contracts connect architectural intent with observable source-level behavior and enable violations to be identified beyond numerical output comparisons alone.

\begin{figure*}[t]
\centering
\begin{fitbox}
\begin{tikzpicture}[x=1cm,y=1cm]
  \node[sem,text width=2.2cm,minimum height=1.45cm] (model) at (1.20,0.90)
    {\textbf{Neural network}\\[2pt]operators and\\tensor dependencies};
  \node[arch,text width=2.2cm,minimum height=1.45cm] (request) at (1.20,-1.20)
    {\textbf{Architecture request}\\[2pt]precision, tiling, PE,\\SIMD, folding, II};

  \node[sem,text width=1.62cm,minimum height=1.45cm] (irf) at (3.95,0.90)
    {\textbf{Functional}\\\textbf{IR} $\mathcal{I}_F$\\[1pt]what is\\computed};
  \node[arch,text width=1.62cm,minimum height=1.45cm] (ira) at (6.25,0.90)
    {\textbf{Architectural}\\\textbf{IR} $\mathcal{I}_A$\\[1pt]mapping $\Phi_v$\\in space/time};
  \node[phys,text width=1.62cm,minimum height=1.45cm] (irl) at (8.55,0.90)
    {\textbf{Lowered}\\\textbf{IR} $\mathcal{I}_L$\\[1pt]loops, types,\\directives};
  \node[contract,text width=1.62cm,minimum height=1.45cm] (con) at (8.55,-1.20)
    {\textbf{Tensor}\\\textbf{contracts}\\[1pt]readiness,\\lifetime,\\issue order};
  \node[ttl] (ctitle) at (6.25,1.95) {FPGAI compiler};
  \begin{scope}[on background layer]
    \node[container,fit=(ctitle)(irf)(irl)(con),inner sep=5pt] (compiler) {};
  \end{scope}

  \node[phys,text width=2.2cm,minimum height=1.45cm] (source) at (11.25,0.90)
    {\textbf{Generated HLS C++}\\[2pt]architecture-\\specific source};
  \node[contract,text width=2.2cm,minimum height=1.45cm] (check) at (11.25,-1.20)
    {\textbf{Source verification}\\[2pt]event interpreter,\\instrumented C++};
  \node[phys,text width=2.2cm,minimum height=1.45cm] (hardware) at (14.80,0.90)
    {\textbf{FPGA toolchain}\\[2pt]C simulation,\\HLS synthesis,\\place and route};
  \node[evidence,text width=2.2cm,minimum height=1.45cm] (meas) at (14.80,-1.20)
    {\textbf{Hardware evidence}\\[2pt]HLS estimates,\\routed timing};

  \draw[flow] (model.east) -- (irf.west);
  \draw[flow] (irf.east) -- (ira.west);
  \draw[flow] (ira.east) -- (irl.west);
  \draw[flow] (request.east) -| (ira.south);
  \draw[flow] (irl.south) -- (con.north);
  \draw[flow] (irl.east) -- (source.west);
  \draw[flow] (con.east) -- (check.west);
  \draw[flow] (source.south) -- (check.north);
  \draw[flow] (source.east) -- (hardware.west);
  \draw[flow] (hardware.south) -- (meas.north);
\end{tikzpicture}
\end{fitbox}

\caption{Overview of FPGAI. A neural network and a per-operator architecture request are compiled through three refinements of one Model IR (Section~\ref{sec:model-ir}). The lowered IR yields both HLS C++ and executable tensor contracts, which are checked against the generated program (Section~\ref{sec:sourcecontracts}). Hardware evidence from the vendor toolchain is reported separately from source evidence (Section~\ref{sec:results}). Colours and border styles denote the same roles in all schematic figures (Figures~\ref{fig:fpgai-overview}--\ref{fig:fanout}); data plots carry their own legends: functional (blue), architectural (green), lowered/hardware (orange, double border), source contracts (purple), and measured evidence (gray, dotted).}
\label{fig:fpgai-overview}
\Description{Block diagram: a neural network and an architecture request enter the FPGAI compiler, which refines a functional IR into an architectural IR and a lowered IR; the lowered IR yields HLS C++ and tensor contracts, which feed source verification and the FPGA toolchain and hardware evidence.}
\end{figure*}
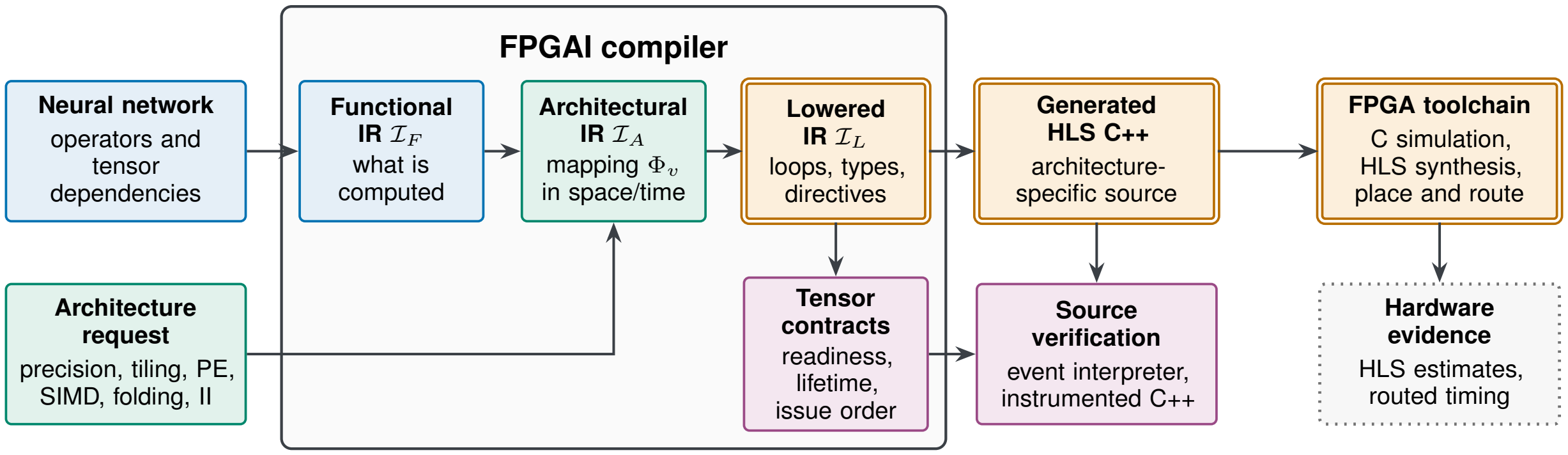

Figure~\ref{fig:fpgai-overview} illustrates how FPGAI is used in practice. A neural network and a set of architectural requirements are provided to the compiler, which resolves the requested mappings and generates HLS C++ for the selected architecture. The compiler also derives source-level contracts that can be checked against generated execution events and instrumented memory operations. The generated source can subsequently be processed by FPGA synthesis and implementation tools to evaluate resource utilization and timing. Source-level correctness checks and physical implementation measurements provide complementary information about the resulting design.

We evaluate FPGAI through experiments designed to examine the relationship between architectural mappings, source-level correctness, memory allocation, and hardware synthesis. The evaluation includes tensor computations with shared intermediate values, generated C++ execution, deliberate modifications of source memory accesses, and comparisons of alternative architectural and storage configurations. These experiments allow us to investigate whether the generated implementations respect the declared tensor contracts and how architectural decisions influence the resulting source and hardware characteristics. In particular, we distinguish improvements in source memory allocation from changes in the resources and timing reported by FPGA implementation tools.

The main contribution of this work is an architecture-aware compilation approach that connects operator-level hardware mappings with explicit and executable constraints on tensor production, consumption, and memory lifetime. Specifically, we contribute:
\begin{itemize}[topsep=3pt,itemsep=2pt]
\item an architecture-aware Model IR in which each operator carries an explicit seven-component space--time mapping $\Phi_v$ that is refined from functional to lowered form with preserved provenance (Section~\ref{sec:model-ir});
\item executable tensor contracts that formalize production, consumption, and lifetime obligations for a bounded class of tensor computations, checked both by a finite event interpreter and by instrumentation of generated C++ (Section~\ref{sec:sourcecontracts});
\item a policy-independent decision interface that classifies candidate architecture edits as certified, rejected, or uncertified using the ordinary compiler (Section~\ref{sec:decisions});
\item an empirical study, comprising fault injection, source storage reuse, an HLS storage factorial, independently mapped neural networks, and routed timing, that separates source conformance from hardware realization (Section~\ref{sec:results}).
\end{itemize}
Throughout, source-level guarantees are kept distinct from properties that can only be established through hardware implementation. Section~\ref{sec:related} relates this work to existing approaches, Section~\ref{sec:discussion} discusses implications and limitations, and Section~\ref{sec:artifact} describes software availability.

\section{Architecture-Aware Model IR and Operator Mappings}
\label{sec:model-ir}

Deploying artificial intelligence models on FPGAs requires translating high-level neural network computations into hardware architectures that satisfy application-specific constraints on latency, throughput, numerical precision, and resource utilization. This translation is challenging because neural network operators exhibit different computational characteristics and may benefit from different degrees of parallelism, pipelining, and memory organization \cite{finn2017,hls4ml2018,heterocl2019}.
Furthermore, architectural decisions made for individual operators affect the production, consumption, and lifetime of intermediate tensors. A compiler must therefore coordinate operator-level hardware mappings while preserving the functional dependencies of the original AI model.

FPGAI is an architecture-aware FPGA compiler for AI models that aims to automate this translation while allowing explicit control over the hardware architecture.
Rather than treating neural network compilation as a direct conversion from operators to hardware code, FPGAI progressively refines a functional model into
an architecture-specific implementation. Its intermediate representation (IR) separates the mathematical meaning of each operator from its spatial and temporal hardware mapping. This separation enables architectural exploration while maintaining a traceable connection between the original model, the selected architecture, and the generated implementation.

The starting point is a functional model, represented as a directed acyclic graph $G=(V,E)$ in which $V$ denotes the set of semantic operators and $E$ denotes the tensor dependencies between them. Because $G$ is acyclic, the dependence relation $\prec_G$ that $E$ induces on operators, and on the work items of dependent operators (\S\ref{sec:spacetime}), is a strict partial order. A compilation additionally targets a device $D$. The graph retains the model inputs, outputs, constants, tensor shapes, operator attributes, numerical semantics, and provenance information.

\subsection{Three levels of one Model IR}
\label{sec:ir-levels}

\begin{figure*}[t]
\centering
\begin{fitbox}
\begin{tikzpicture}[x=1cm,y=1cm]
  \node[plabel] at (0.00,7.10) {(a) Progressive refinement of one Model IR};
  \node[sem,text width=3.05cm,minimum height=2.45cm] (fun) at (1.95,5.20)
    {\ft{Functional IR $\mathcal{I}_F$}\\[2pt]operator meaning\\tensor dependencies\\iteration domain $\mathcal{I}_v$\\[2pt]\emph{what is computed}};
  \node[arch,text width=3.25cm,minimum height=2.45cm] (arch) at (8.20,5.20)
    {\ft{Architectural IR $\mathcal{I}_A$}\\[2pt]$\Phi_v=(q,\kappa,r,p,\ell,f,g)$\\precision, tiling\\replicas, PEs, SIMD lanes\\folding, pipelining\\[2pt]\emph{space--time realization}};
  \node[phys,text width=3.05cm,minimum height=2.45cm] (low) at (14.45,5.20)
    {\ft{Lowered IR $\mathcal{I}_L$}\\[2pt]numeric types\\loop and tile structure\\replication and lanes\\fold schedule, pipeline\\[2pt]\emph{HLS realization}};
  \draw[flow] (fun) -- node[elab,above=2pt]{attach mapping $\Phi_v$} (arch);
  \draw[flow] (arch) -- node[elab,above=2pt]{resolve and lower} (low);
  \node[box,draw=black!45,fill=black!3,text width=15.60cm] (inv) at (8.20,2.95)
    {\textbf{Invariant.} Functional operator identity and tensor dependencies are preserved; refinement changes the spatial and temporal realization, not what the operator computes.};
  \foreach \n in {fun,arch,low} \draw[meta] (\n.south) -- (\n.south |- inv.north);

  \node[plabel] at (0.00,1.80) {(b) Architecture resolution, materialization and evidence};
  \node[arch,text width=2.30cm,minimum height=2.15cm] (req) at (1.30,0)
    {\ft{Requested}\\\ft{architecture} $A_{\mathrm{req}}$\\[2pt]precision, PE, SIMD,\\folding, tiles,\\pipeline, replicas};
  \node[stage,text width=2.30cm,minimum height=2.15cm] (res) at (4.75,0)
    {\ft{Resolver}\\[2pt]model legality\\implementation\\capability\\device constraints};
  \node[arch,text width=2.30cm,minimum height=2.15cm] (eff) at (8.20,0)
    {\ft{Effective}\\\ft{mapping} $\Phi^\star$\\[2pt]space assignment\\time assignment\\numerical format};
  \node[phys,text width=2.30cm,minimum height=2.15cm] (hls) at (11.65,0)
    {\ft{HLS}\\\ft{materialization}\\[2pt]types, loops, tiles\\unroll, replication\\pipeline directives};
  \node[evidence,text width=2.30cm,minimum height=2.15cm] (ev) at (15.10,0)
    {\ft{Evidence}\\[2pt]source events\\host C++, C sim.\\HLS estimates\\routed OOC timing};
  \draw[flow] (req) -- (res);
  \draw[flow] (res) -- (eff);
  \draw[flow] (eff) -- (hls);
  \draw[flow] (hls) -- (ev);
  \node[derived,text width=2.30cm,minimum height=0.95cm] (block) at (4.75,-2.15)
    {\ft{Blocker} $\bot_A$\\request and reason};
  \draw[rejflow] (res.south) -- node[elab,right=3pt,text=failC]{infeasible} (block.north);
  \draw[meta] (ev.south) -- (15.10,-3.10) -- (1.30,-3.10) -- (req.south);
  \node[note,fill=white,inner sep=2pt] at (10.00,-3.10)
    {provenance links each observation to the request and effective mapping};
\end{tikzpicture}
\end{fitbox}
\caption{From functional model to hardware evidence. (a)~One Model IR is progressively refined: an explicit space--time mapping $\Phi_v$ is attached to each functional operator and subsequently lowered into HLS-ready mechanisms, while the functional computation remains fixed. (b)~A requested architecture is resolved either to a legal effective mapping $\Phi^\star$ or to an explicit blocker $\bot_A$. The effective mapping is materialized as HLS source, and each evidence stage is linked back to the request through provenance. Board-level execution is not evaluated in this paper.}
\label{fig:progressive-ir}
\Description{Two-panel diagram: (a) functional, architectural and lowered IR boxes connected left to right above an invariant bar; (b) a pipeline from requested architecture through resolver, effective mapping and HLS materialization to evidence, with a rejection branch to a blocker and a dashed provenance link back to the request.}
\end{figure*}
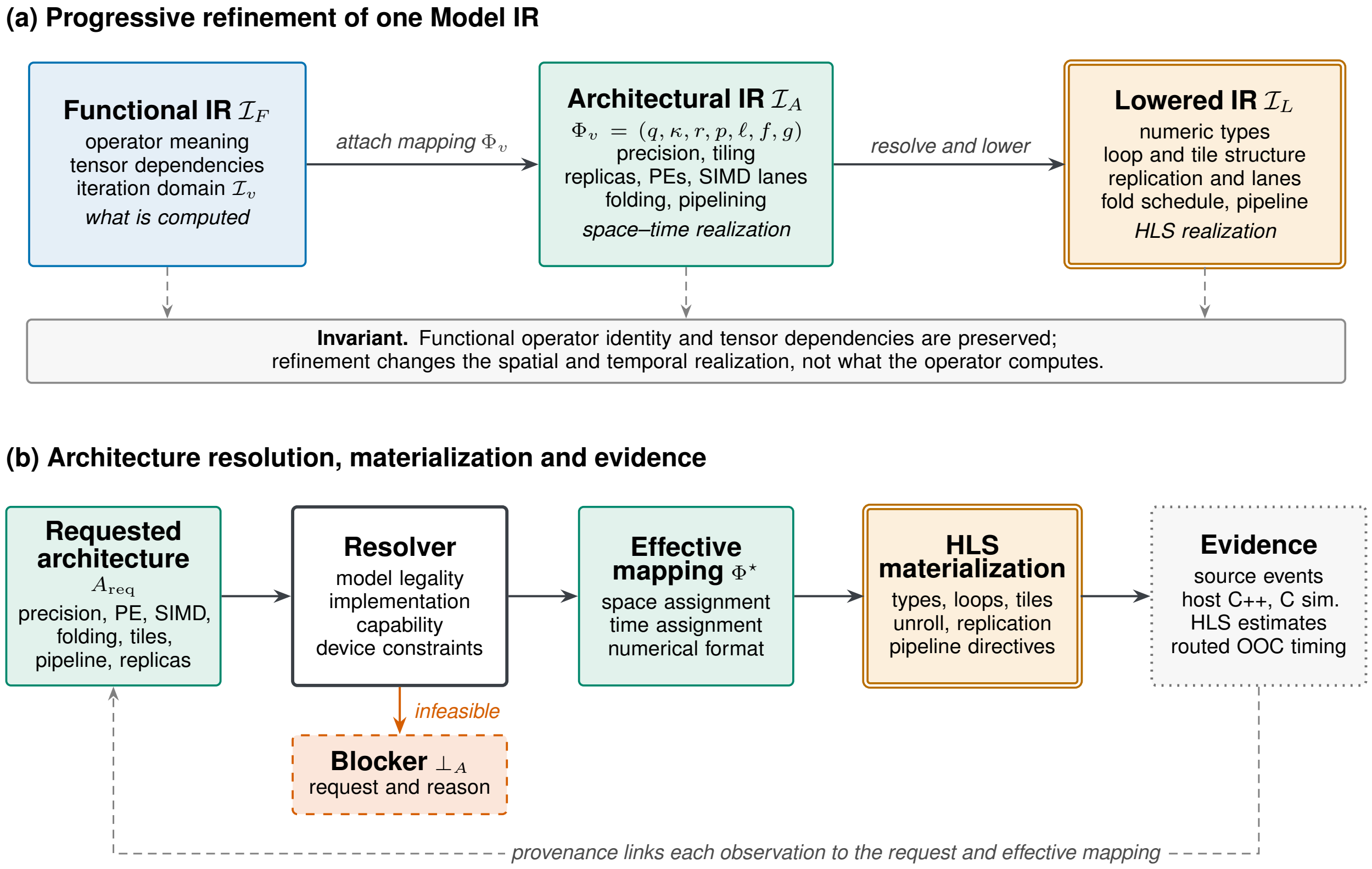

FPGAI preserves these functional entities throughout three progressive representations: the functional model IR, the architectural model IR, and the lowered model IR. Each representation adds implementation information without redefining the underlying
computation, as illustrated in
Figure~\ref{fig:progressive-ir}(a).

\paragraph{Functional model IR}
The functional model IR $\mathcal{I}_{F}$ defines what is computed. A convolution remains a convolution, a matrix multiplication remains a matrix multiplication, and tensor edges preserve their mathematical identities and dependencies. At this level, there is intentionally no commitment to PE count, SIMD width, serialization, tile size, or pipeline organization.

Each operator $v\in V$ has a logical iteration domain $\mathcal{I}_v\subseteq\mathbb{Z}^{d_v}$. The dimension $d_v$ depends on operator semantics. A GEMM may use logical coordinates $(i,j,k)$; a convolution may use output channel, input channel, height, width, and kernel coordinates. The iteration domain is a functional object: it describes the logical work required by the operator, not where or when that work executes.

\paragraph{Architectural model IR}
The architectural model IR $\mathcal{I}_{A}$ extends the
functional model IR $\mathcal{I}_{F}$ by associating each
operator with an explicit hardware architecture mapping.
For each operator $v \in V$, this mapping is denoted by
$\Phi_v$ and specifies how its logical iterations are
distributed across hardware resources and organized in
time. Thus, $\Phi_v$ is an operator-level component of
$\mathcal{I}_{A}$, while $\mathcal{I}_{A}$ represents the
architectural organization of the complete model.

For a logical iteration $i \in \mathcal{I}_v$, the
architecture mapping is defined as

\begin{equation}
\Phi_v(i)=
\left(
q_v(i),
\kappa_v(i),
r_v(i),
p_v(i),
\ell_v(i),
f_v(i),
g_v(i)
\right),
\label{eq:phi}
\end{equation}

where the seven components describe complementary aspects
of the hardware implementation. The numerical representation
$q_v(i)$ determines the arithmetic format, while
$\kappa_v(i)$ identifies the tile to which the iteration
belongs. Spatial organization is described by $r_v(i)$,
which assigns work to a coarse parallel replica or work
group, $p_v(i)$, which identifies the processing element,
and $\ell_v(i)$, which specifies the SIMD lane.
The temporal organization is captured by $f_v(i)$,
which describes serialization and hardware reuse, and
$g_v(i)$, which represents the pipeline execution relation
or stage. Together, these components express how the
logical computation is mapped onto an architecture without
changing the functional meaning of the operator.

The user does not write $\Phi_v$ directly. Instead, each operator receives a requested architecture vector
\begin{equation}
A_v=\bigl(b_v,\;T_v,\;P_v,\;N_{\mathrm{PE},v},\;N_{\mathrm{SIMD},v},\;N_{\mathrm{fold},v},\;II_{\mathrm{req},v}\bigr),
\label{eq:architecture-vector}
\end{equation}
comprising a numerical format $b_v$, a tile shape $T_v$, a coarse parallelism $P_v$, a processing-element (PE) count $N_{\mathrm{PE},v}$, a SIMD width $N_{\mathrm{SIMD},v}$, a serialization (folding) factor $N_{\mathrm{fold},v}$, and a requested initiation interval $II_{\mathrm{req},v}$. Requests may be given at several scopes (Section~\ref{sec:scope}).

The mapping of Eq.~\eqref{eq:phi} is the central semantic object of the paper. Once resolved, it is a function $\Phi_v:\mathcal{I}_v\rightarrow\mathcal{Q}_v\times\mathcal{K}_v\times\cdots\times\mathcal{G}_v$ whose codomain factors are the admissible numerical formats, tiles, coarse replicas, PEs, SIMD lanes, serialization steps, and pipeline schedule states. The user-facing architecture vector in Eq.~\eqref{eq:architecture-vector} constrains the admissible range and organization of this mapping; it is not itself the physical implementation. A property may be constant over the full iteration domain or vary over explicitly scoped regions, but such variation remains part of the resolved architecture rather than being introduced implicitly by the backend. To determine whether an architectural mapping is valid, we must ensure that logical operations are assigned to hardware resources without conflicting execution requirements and that their computational dependencies are preserved. For this purpose, we distinguish the spatial and temporal components of the mapping as
\begin{equation}
\sigma_v(i)=(r_v(i),p_v(i),\ell_v(i)),
\qquad
\tau_v(i)=(f_v(i),g_v(i)),
\label{eq:space-time-coordinates}
\end{equation}
where $\sigma_v$ is the declared spatial execution coordinate and $\tau_v$ is the declared temporal coordinate. The exact cycle schedule remains implementation dependent; the IR records the portable architecture relation that the selected backend must preserve.

Architecture refinement is valid only when it preserves the intended functional computation under the declared numerical semantics. For an evaluation set $\mathcal{X}$, reference execution $\mathcal{F}(G,x)$, compiled observation $\mathcal{O}(G,\Phi,D,x)$, application-appropriate distance $d$, and tolerance $\varepsilon$, the empirical preservation criterion is
\begin{equation}
\forall x\in\mathcal{X}:\quad
d\!\left(\mathcal{O}(G,\Phi,D,x),\mathcal{F}(G,x)\right)\le\varepsilon.
\label{eq:empirical-preservation}
\end{equation}
This condition is an experimental correctness criterion, not a proof over all inputs. It separates architectural variation from unintended changes in model semantics.

\paragraph{Lowered model IR}
The lowered model IR $\mathcal{I}_{L}$ records the target-resolved implementation mechanisms required to realize $\Phi_v$. For an HLS backend these may include concrete loop nests, generated tile loops, unroll/vectorization structure, PE replication, folded iteration schedules, pipeline boundaries, initiation-interval requests, backend-ready numeric types, and explicit tail handling.

The lowered representation does not redefine the model. It is a resolved realization of the functional operator under a particular architecture and target; where several backend encodings are semantically equivalent, the compiler may choose among them without changing the effective architecture. The compiler therefore maintains a provenance chain $v\rightarrow\Phi_v\rightarrow\mathcal{I}_{L,v}\rightarrow\HLS_v\rightarrow\mathrm{Ev}_v$ from functional operator $v$ to architecture semantics, lowered mechanisms, generated HLS $\HLS_v$, and associated evidence $\mathrm{Ev}_v$.

\subsection{Spatial and temporal coordinates}
\label{sec:spacetime}

\begin{figure*}[t]
\centering
\begin{fitbox}
\begin{tikzpicture}[x=1cm,y=1cm]
  \node[sem,text width=2.45cm,minimum height=2.10cm] (domain) at (1.40,0.60)
    {\ft{Logical iteration}\\\ft{domain}\\[3pt]$i\in\mathcal{I}_v$\\e.g.\ $(m,n,k)$\\[1pt]functional work};

  \foreach \y/\lab in {2.40/{structure},1.20/{space},0.00/{time},-1.20/{numerics}} {
    \draw[black!25, line width=0.5pt, rounded corners=2pt, fill=black!2] (4.00,\y-0.50) rectangle (16.40,\y+0.50);
    \node[font=\sffamily\scriptsize\bfseries, text=black!60, anchor=west] at (4.12,\y) {\lab};
  }
  \tikzset{comp/.style={arch,text width=1.95cm,minimum height=0.72cm}}
  \node[comp] (tile) at (7.00,2.40)  {\textbf{Tile} \ $\kappa(i)$};
  \node[comp] (rep)  at (7.00,1.20)  {\textbf{Replica} \ $r(i)$};
  \node[comp] (pe)   at (10.60,1.20) {\textbf{PE} \ $p(i)$};
  \node[comp] (lane) at (14.20,1.20) {\textbf{SIMD lane} \ $\ell(i)$};
  \node[comp] (fold) at (7.00,0.00)  {\textbf{Reuse step} \ $f(i)$};
  \node[comp] (pipe) at (10.60,0.00) {\textbf{Pipeline} \ $g(i)$};
  \node[comp] (prec) at (7.00,-1.20) {\textbf{Precision} \ $q(i)$};

  \draw[flow] (rep) -- node[elab,above=1pt,fill=black!2]{contains} (pe);
  \draw[flow] (pe) -- node[elab,above=1pt,fill=black!2]{contains} (lane);
  \draw[flow] (fold) -- node[elab,above=1pt,fill=black!2]{pipelined by} (pipe);

  \draw[line width=0.75pt,draw=arrowC] (domain.east) -- (3.30,0.60);
  \draw[line width=0.75pt,draw=arrowC] (3.30,-1.20) -- (3.30,2.40);
  \foreach \y in {2.40,1.20,0.00,-1.20} \draw[flow] (3.30,\y) -- (4.00,\y);
  \node[elab,above=1pt] at (2.95,0.60) {$\Phi_v$};
\end{tikzpicture}
\end{fitbox}
\caption{Space--time architecture mapping of one logical operator. The seven user-visible architecture dimensions are components of a single mapping $\Phi_v$ rather than unrelated backend flags: the spatial coordinates $(r,p,\ell)$ determine where logical work executes, $f$ and $g$ determine when reused and pipelined execution occurs, $\kappa$ structures the iteration domain, and $q$ defines its numerical interpretation.}
\label{fig:spacetime}
\Description{Diagram: a logical iteration domain fans out through the mapping Phi_v to four lanes labelled structure (tile), space (replica containing PE containing SIMD lane), time (reuse step pipelined by pipeline) and numerics (precision).}
\end{figure*}
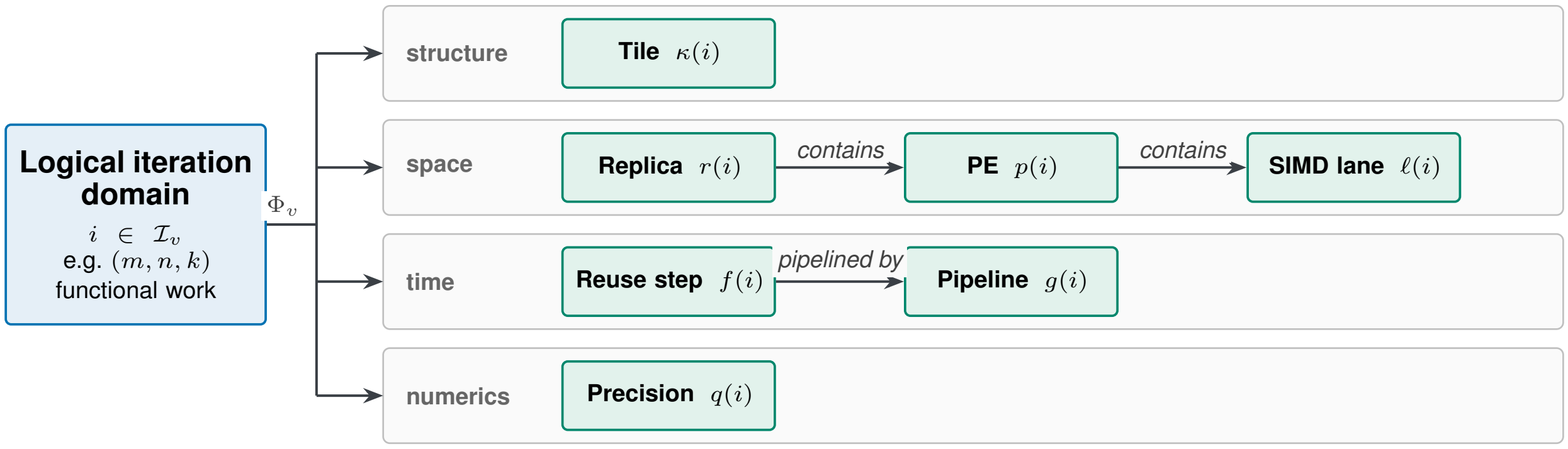

Figure~\ref{fig:spacetime} groups the seven components of $\Phi_v$ by role: structure, space, time and numerics. We describe them in that order.

\paragraph{Structure: tiling $\kappa$}
The tile mapping $\kappa_v$ covers the logical iteration domain with a set of tiles $\Theta_v$; when tiles are intended to be non-overlapping, they are also pairwise disjoint:
\begin{equation}
\mathcal{I}_v=\bigcup_{\theta\in\Theta_v}\mathcal{I}_{v,\theta},
\qquad
\mathcal{I}_{v,\theta_1}\cap\mathcal{I}_{v,\theta_2}=\varnothing
\quad(\theta_1\neq\theta_2).
\label{eq:tiling}
\end{equation}
For matrix multiplication, a tile can be parameterized by $T=(T_M,T_N,T_K)$. For convolution, tile dimensions can refer to output channels, input channels, spatial coordinates, and kernel loops. Non-divisible dimensions require explicit tail, mask, or padding semantics; silent truncation is illegal.

\paragraph{Space: replicas $r$, processing elements $p$ and SIMD lanes $\ell$}
The spatial components state where logical work executes, at three nested granularities. The coarse mapping $r_v(i)$ assigns work to a replica or independently active work group, such as independently processed tiles, output groups, or replicated operator instances; it is intentionally distinct from PE and SIMD structure. Within a replica, $p_v(i)$ assigns work to a processing element (PE), an operator-local compute structure with a stable semantic role defined by the selected implementation. For a dense layer a PE may own one or more output-neuron groups; for matrix multiplication it may own rows, columns, or tiles; for convolution it may correspond to output-channel or spatial groups. The PE interpretation is part of the operator implementation contract and must be explicit: a value such as $N_{\mathrm{PE}}=4$ is not meaningful if the compiler cannot state what is replicated four times. Finally, $\ell_v(i)$ assigns work to SIMD lanes within a PE, expressing lane-level arithmetic concurrency rather than independent PE-level concurrency.

The three spatial components are bounded by the requested cardinalities,
\begin{equation}
|\operatorname{range}(r_v)|\le P_v,
\qquad
|\operatorname{range}(p_v)|\le N_{\mathrm{PE},v},
\qquad
|\operatorname{range}(\ell_v)|\le N_{\mathrm{SIMD},v},
\label{eq:capacity}
\end{equation}
which gives a declared spatial width $W_{\mathrm{decl}}=P_v N_{\mathrm{PE},v} N_{\mathrm{SIMD},v}$. This width is not treated as a performance law. Dependencies, memory access, routing, resource packing, and pipeline feasibility can prevent linear speedup.

\paragraph{Time: serialization $f$ and pipelining $g$}
The temporal components state when work executes. The mapping $f_v(i)$ identifies the reuse or folding step at which work executes on its assigned spatial structure. Serialization is therefore not merely ``less parallelism'': it is an explicit mapping of multiple logical operations onto reused hardware across time. When two distinct logical iterations occupy the same exclusive spatial coordinate and the selected implementation does not permit them to issue simultaneously on that resource, their temporal assignments must differ:
\begin{equation}
\sigma_v(i)=\sigma_v(j)\;\Rightarrow\;\tau_v(i)\neq\tau_v(j)
\qquad(i\neq j).
\label{eq:collision}
\end{equation}
The backend-specific schedule refines $\tau_v$ into concrete cycle-level issue times, so Eq.~\eqref{eq:collision} expresses collision freedom at the portable architecture level without assuming one universal microarchitecture.

The mapping $g_v(i)$ describes the pipeline execution relation for logical work, and FPGAI distinguishes an architecture request for overlap from the physical result achieved by the HLS tool. For a functional dependence $i\prec_G j$ with effective latency $\lambda(i)$, a legal schedule, which assigns each iteration a cycle-level issue time $t(\cdot)$ refining $\tau_v$, must satisfy
\begin{equation}
t(j)\ge t(i)+\lambda(i),
\label{eq:dependency-preservation}
\end{equation}
under the selected implementation semantics. Where an initiation interval is meaningful, the request may specify $II_{\mathrm{req}}\ge 1$. The compiler may emit an HLS pipeline request, but the architecture is reported as successfully realized only if later evidence establishes the effective schedule/II consistent with the claim being made.

\paragraph{Numerics: precision $q$}
The numerical representation $q_v(i)$ specifies the arithmetic format used to execute a logical iteration, including the precision and numerical interpretation of intermediate computations. This choice influences both the numerical accuracy and the hardware resources required by an implementation. Reduced precision can decrease arithmetic and storage requirements, but may introduce deviations from the reference computation. FPGAI therefore evaluates numerical agreement when assessing candidate architectures, without prescribing a particular quantization training method. For a reference tensor $x$ with $N$ elements and its compiled counterpart $\hat{x}$, we use the root mean square error and the maximum absolute error,
\begin{equation}
\operatorname{RMSE}(x,\hat{x})=\sqrt{\frac{1}{N}\sum_{j=1}^{N}(x_j-\hat{x}_j)^2},
\qquad
E_{\max}(x,\hat{x})=\max_j |x_j-\hat{x}_j|.
\end{equation}
RMSE captures deviations distributed across the tensor, whereas $E_{\max}$ detects localized discrepancies that an aggregate measure may obscure. A candidate architecture is considered numerically acceptable only when the measured deviations satisfy the specified acceptance criteria for the evaluated inputs.

\subsection{Architecture resolution and legality}
\label{sec:resolution}

A useful architecture IR must represent not only valid designs but also why a requested design is invalid. Given a requested architecture $A_{\mathrm{req}}$ for graph $G$ and target $D$, FPGAI computes $\Phi^\star=\operatorname{Resolve}(G,A_{\mathrm{req}},D)$. The result is either a legal effective mapping, written $\Phi^\star\models A_{\mathrm{req}}$, or an explicit blocker $\Phi^\star=\bot_{A}$ that records the request and the reason it failed. Figure~\ref{fig:progressive-ir}(b) summarizes this resolution step and the evidence that follows it. A legal mapping must satisfy the conditions in Table~\ref{tab:legality}, most of which were introduced with the corresponding mapping component in Section~\ref{sec:spacetime}. Operator implementations may refine a condition, for example when one resource can issue several operations per cycle, and may attach further implementation-specific capacity constraints.

\begin{table}[tbp]
\centering
\caption{Legality conditions checked by $\operatorname{Resolve}$ for each operator $v$.}
\label{tab:legality}
\small
\renewcommand{\arraystretch}{1.18}
\setlength{\tabcolsep}{4pt}
\begin{tabularx}{\linewidth}{@{}>{\raggedright\arraybackslash}p{3.0cm}>{\raggedright\arraybackslash}X>{\raggedright\arraybackslash}p{2.1cm}@{}}
\toprule
Condition & Requirement & Defined in \\
\midrule
Coverage & Every logical iteration is mapped: $\forall i\in\mathcal{I}_v$, $\Phi_v(i)$ is defined, so no transformation silently drops work. & this table \\
Capacity & Replica, PE and SIMD ranges respect the requested cardinalities $P_v$, $N_{\mathrm{PE},v}$, $N_{\mathrm{SIMD},v}$. & Eq.~\eqref{eq:capacity} \\
Collision freedom & Iterations on the same exclusive spatial resource occupy distinct temporal coordinates. & Eq.~\eqref{eq:collision} \\
Dependence preservation & The refined schedule respects every functional dependence; pipelining may overlap only independent or properly staged work. & Eq.~\eqref{eq:dependency-preservation} \\
Tile legality & Tiles cover the iteration domain, obey the intended disjointness, and handle non-divisible dimensions explicitly. & Eq.~\eqref{eq:tiling} \\
\bottomrule
\end{tabularx}
\end{table}

Hardware resource availability imposes additional constraints on the architectures that can be implemented on a target FPGA. For a resolved mapping $\Phi$ of $G$ on device $D$, we write the required hardware resources as a vector $R(\Phi,G,D)=(R_{\mathrm{LUT}},R_{\mathrm{FF}},R_{\mathrm{DSP}},R_{\mathrm{BRAM}},\ldots)$ of lookup tables, flip-flops, DSP blocks, block RAMs and, where applicable, other device-specific resources. These quantities describe resource demand obtained from synthesis or implementation reports, or from an explicitly identified approximation when such an estimate is available.

Let $\mathcal{J}(D)$ denote the set of resource types considered for device $D$. For each resource type $k \in \mathcal{J}(D)$, let $R_k(\Phi,G,D)$ denote the corresponding resource demand and $C_k(D)$ the available capacity of that resource on the target device. A candidate architecture satisfies the resource constraints when

\begin{equation}
R_k(\Phi,G,D) \leq C_k(D),
\qquad
\forall k \in \mathcal{J}(D),
\label{eq:resource-feasibility}
\end{equation}

provided that the required resource measurements or estimates are available. When resource demand has not been established, feasibility remains unknown rather than being assumed. Resource feasibility is therefore evaluated relative to the available evidence and does not, by itself, establish timing closure or successful physical implementation.

Which checks apply depends on the evidence available. For the bounded source-level decision study, only declared source constraints are used as admission predicates; no actual physical resource estimator is assumed. Separately measured HLS and routed capacities cannot be inferred from the source bound. For experimental reporting, admissibility is evidence-level dependent. Let $\Psi_{\mathcal{E}}$ be the checks required by a specific evidence stage $\mathcal{E}$; the set contains numerical equivalence only at stages that actually exercise numerical behavior, and physical timing and design-rule checks only when implementation evidence is available. We write
\begin{equation}
\operatorname{Valid}_{\mathcal{E}}(A)=\bigwedge_{\psi\in\Psi_{\mathcal{E}}}\psi(A),
\label{eq:validity-predicate}
\end{equation}
where each unmeasured required predicate has status \emph{unknown}, never implicitly true. Therefore source certification does not imply HLS timing feasibility, and HLS scheduling estimates cannot be promoted to routed setup/hold closure or board performance.

Finally, the requested architecture is not assumed to equal the effective architecture $A_{\mathrm{eff}}=\operatorname{Project}(\Phi^\star)$, a summary derived from the resolved mapping. This distinction leads to target-relative architecture equivalence for requests that resolve to legal mappings:
\begin{equation}
A_1
\equiv_{G,D}
A_2
\iff
\operatorname{Resolve}(G,A_1,D)
=
\operatorname{Resolve}(G,A_2,D).
\label{eq:architecture-equivalence}
\end{equation}
Two syntactically different requests that resolve to the same mapping therefore represent one effective architecture point, not two independent physical designs.

\subsection{Scoped architecture decisions}
\label{sec:scope}

A flat global parameter set is insufficient because different operators can require different spatial and temporal organizations. FPGAI therefore supports scoped architecture semantics.

Requests can be given at four ordered scopes: model, region, operator and loop. For an architecture property $a$ and object $x$, a property-specific resolution function $\Lambda_a$ combines them into the effective request $a_{\mathrm{req}}(x)=\Lambda_a(a_{\mathrm{model}},a_{\mathrm{region}},a_{\mathrm{op}},a_{\mathrm{loop}})$.

The function $\Lambda_a$ is not assumed to be simple textual override. A local PE request may refine a model default, while a resource constraint can restrict rather than replace lower-level choices. The important property is that the source scope of each effective architectural decision remains identifiable.

For example, a model may request 12-bit precision and two PEs by default, while a dominant GEMM operator requests eight PEs, four SIMD lanes, a specific $(T_M,T_N,T_K)$ tile, and target $II=1$. The effective mapping is resolved for the local operator while preserving the origin of each value.

Backend-local implementation details remain distinct. A compiler-generated loop variable, a particular HLS pragma spelling, or an implementation-specific loop interchange is not automatically promoted to portable architecture semantics. It becomes evidence of a semantic request only through the lowering provenance chain.

\subsection{Lowering to synthesizable source}
\label{sec:hls}

The HLS backend consumes $\mathcal{I}_{L}$ rather than reading user-facing architecture configuration directly. This separation prevents the HLS emitter from silently becoming the semantic resolver.

A resolved architecture is materialized through a set of backend mechanisms whose relation to the semantic mapping remains explicit. The numerical component $q$ becomes a fixed-width or fixed-point HLS/C++ representation. The tiling component $\kappa$ becomes explicit tile loops, local bounds, and boundary handling. Coarse parallelism $r$ becomes replicated operator or work-group structures, while the PE mapping $p$ becomes replicated PE compute structures or PE-indexed loop partitions. The lane mapping $\ell$ becomes vectorized or unrolled inner arithmetic, temporal reuse $f$ becomes folded loops and reuse schedules, and the pipeline relation $g$ becomes pipeline staging together with HLS pipeline or initiation-interval directives where the selected implementation supports them. These lowerings are implementation mechanisms for the resolved semantics rather than independent architecture decisions.

Different HLS source encodings may be equivalent realizations of the same architecture semantics. Therefore FPGAI does not define architecture by one particular pragma or source template. The backend must instead satisfy the resolved mapping, $\operatorname{EmitHLS}(\mathcal{I}_{L})\models\Phi^\star$.

If generated source requests $II=1$ but synthesis reports a larger achieved initiation interval, the request and observation are kept distinct. Emitting a directive is source-level evidence of intent; satisfying that request is a separately established synthesis or implementation result.

\section{Source Contracts and Executable Checking}
\label{sec:sourcecontracts}
An architecture mapping changes when tensor elements become available and how long they must be retained. This section turns these obligations into executable checks. Figure~\ref{fig:fanout}(a) shows the minimal case that motivates them: a tensor shared by two readers with independently selected mappings.

\subsection{Finite operational semantics}
\label{sec:semantics}
For the admitted static source families, define a finite typed tensor-element value $u=(\text{tensor},\text{index})$ and its expected producer contributions $\operatorname{Terms}(u)$ and required consumer tokens $\operatorname{Use}(u)$. The supported event alphabet is
\begin{equation}
\begin{aligned}
\operatorname{CONTRIBUTE}(u,k)&\quad\text{a unique producer reduction term},\\
\operatorname{COMMIT}(u)&\quad\text{completed element becomes readable},\\
\operatorname{READ}(u,c)&\quad\text{declared consumer $c$ reads element $u$}.
\end{aligned}
\label{eq:events}
\end{equation}
A finite source trace $e_0,e_1,\ldots,e_{m-1}$ is interpreted by a partial operational transition system. The interpreter state consists of the set $\mathrm{Com}$ of committed values, observed terms $K(u)$, observed consumers $\mathrm{Rd}(u)$, and a partial live-address map $\mathrm{Occ}:\text{scratch address}\rightharpoonup\text{value}$.

An event is admissible only if its tensor/consumer identity and indices are well formed and the following obligations hold: a contribution has a new expected reduction index; a commit follows all required producer terms (or completion of its required incoming reads); a read is by a unique declared consumer after commit while the address holds exactly that value; and the scratch slot is released only after $\mathrm{Rd}(u)=\operatorname{Use}(u)$. Distinct checks validate expected operator-specific $\Phi$ ownership and the supported source issue-order relation. Event acceptance is defined by \emph{all} relevant checks, not just a numeric output check.

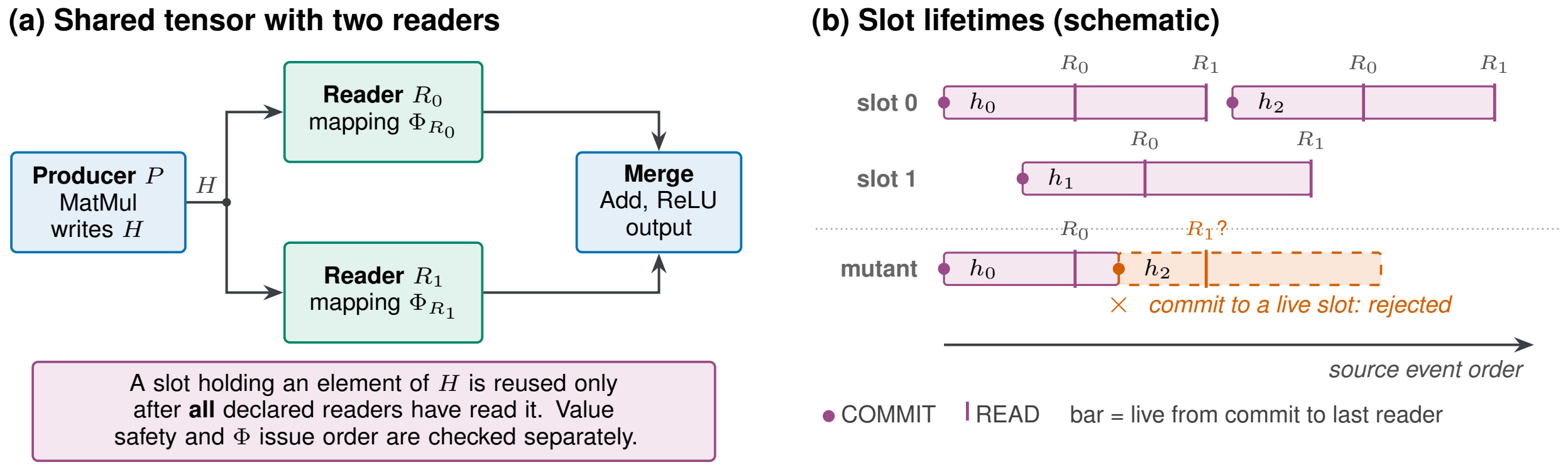
\begin{figure}[t]
\centering
\begin{fitbox}
\begin{tikzpicture}[x=1cm,y=1cm]
  \node[plabel] at (0.00,2.05) {(a) Shared tensor with two readers};
  \node[sem,text width=1.55cm,minimum height=1.05cm] (p) at (0.95,0)
    {\textbf{Producer} $P$\\MatMul\\writes $H$};
  \node[arch,text width=1.80cm,minimum height=1.05cm] (a) at (3.95,0.95)
    {\textbf{Reader} $R_0$\\mapping $\Phi_{R_0}$};
  \node[arch,text width=1.80cm,minimum height=1.05cm] (b) at (3.95,-0.95)
    {\textbf{Reader} $R_1$\\mapping $\Phi_{R_1}$};
  \node[sem,text width=1.45cm,minimum height=1.05cm] (m) at (6.85,0)
    {\textbf{Merge}\\Add, ReLU\\output};
  \coordinate (split) at (2.30,0);
  \draw[line width=0.75pt,draw=arrowC] (p.east) -- node[elab,above=1pt]{$H$} (split);
  \fill[arrowC] (split) circle (1.3pt);
  \draw[flow] (split) |- (a.west);
  \draw[flow] (split) |- (b.west);
  \draw[flow] (a.east) -| (m.north);
  \draw[flow] (b.east) -| (m.south);
  \node[contract,text width=6.90cm] at (3.85,-2.20)
    {A slot holding an element of $H$ is reused only after \textbf{all} declared readers have read it. Value safety and $\Phi$ issue order are checked separately.};

  \def\tx#1{\fpeval{9.85+0.92*(#1)}}
  \node[plabel] at (8.45,2.05) {(b) Slot lifetimes (schematic)};
  \foreach \y/\lab in {1.05/{slot 0},0.25/{slot 1},-0.70/{mutant}} \node[font=\sffamily\scriptsize\bfseries,text=black!60,anchor=east] at (9.70,\y) {\lab};
  \draw[divider,densely dotted] (8.50,-0.28) -- (16.35,-0.28);
  \tikzset{life/.style={draw=verC,fill=verF,line width=0.6pt,rounded corners=1pt}}
  \draw[life] (\tx{0.0},0.88) rectangle (\tx{3.0},1.22);   \node at (\tx{0.45},1.05) {$h_0$};
  \draw[life] (\tx{3.3},0.88) rectangle (\tx{6.3},1.22);   \node at (\tx{3.75},1.05) {$h_2$};
  \draw[life] (\tx{0.9},0.08) rectangle (\tx{4.2},0.42);   \node at (\tx{1.35},0.25) {$h_1$};
  \draw[life] (\tx{0.0},-0.87) rectangle (\tx{2.0},-0.53); \node at (\tx{0.45},-0.70) {$h_0$};
  \draw[derived,rounded corners=1pt] (\tx{2.0},-0.87) rectangle (\tx{5.0},-0.53); \node at (\tx{2.45},-0.70) {$h_2$};
  \foreach \t/\y in {0.0/1.05,3.3/1.05,0.9/0.25,0.0/-0.70} \fill[verC] (\tx{\t},\y) circle (1.8pt);
  \fill[failC] (\tx{2.0},-0.70) circle (1.8pt);
  \foreach \t/\y/\r in {1.5/1.05/R_0,3.0/1.05/R_1,2.3/0.25/R_0,4.2/0.25/R_1,4.8/1.05/R_0,6.3/1.05/R_1,1.5/-0.70/R_0}
    {\draw[line width=0.9pt,draw=verC] (\tx{\t},\y-0.20) -- (\tx{\t},\y+0.20); \node[above=0.5pt,font=\sffamily\tiny,text=black!70] at (\tx{\t},\y+0.17) {$\r$};}
  \draw[line width=0.9pt,draw=failC] (\tx{3.0},-0.90) -- (\tx{3.0},-0.50); \node[above=0.5pt,font=\sffamily\tiny,text=failC] at (\tx{3.0},-0.53) {$R_1$?};
  \node[font=\sffamily\footnotesize\bfseries,text=failC] at (\tx{2.0},-1.08) {$\times$};
  \node[note,text=failC,anchor=west] at (\tx{2.2},-1.10) {commit to a live slot: rejected};
  \draw[flow] (\tx{0.0},-1.50) -- (\tx{6.75},-1.50) node[below left=1pt and 0pt,note,fill=none]{source event order};
  \node[anchor=west,font=\sffamily\scriptsize,text=black!75] at (8.45,-2.20)
    {\tikz\fill[verC] (0,0) circle (1.8pt);\ COMMIT \quad \tikz\draw[line width=0.9pt,draw=verC] (0,-0.1)--(0,0.1);\ READ \quad bar = live from commit to last reader};
\end{tikzpicture}
\end{fitbox}
\caption{Bounded multi-reader source contract. (a)~A tensor $H$ produced by a MatMul is consumed by two readers with independently selected mappings. Arrows denote typed tensor dependencies, not hardware-cycle memory-port scheduling. (b)~Schematic of the source-level lifetime rule for elements $h_j$ of $H$ (illustrative, not measured data). Each element occupies a scalar scratch slot from \textsf{COMMIT} to its last required \textsf{READ}; slot~0 is legally reused by $h_2$ after $R_1$ has read $h_0$. In the mutant row, $h_2$ is committed to slot~0 while $h_0$ still awaits $R_1$: the event interpreter rejects the commit, and in instrumented C++ the subsequent read by $R_1$ would observe the wrong occupant.}
\label{fig:fanout}
\Description{Two-panel figure: (a) a MatMul producer writes tensor H, which is read by two readers with different mappings that merge into an Add and ReLU output; (b) a timeline of scratch-slot lifetimes showing legal reuse of slot 0 after both readers, and a mutant row in which a commit to a live slot is rejected.}
\end{figure}

\begin{proposition}[Source read safety]
Suppose the finite functional model correctly enumerates $\operatorname{Terms}(u)$ and $\operatorname{Use}(u)$ for every supported value, and the event interpreter accepts a trace only when each prefix obeys the operational checks above. Then every accepted $\operatorname{READ}(u,c)$ observes a committed value whose required producer obligations have completed and whose live scratch address still denotes $u$.
\end{proposition}
\noindent\emph{Proof sketch.} Initially no value is committed or live. A contribution only records a new expected term. A commit is admitted only after the complete prerequisite set and when its address is available. A read is admitted only after commit and only for the current live occupant. Induction over trace prefixes establishes the stated property. This proof is conditional on the correctness of the obligation sets and applies to the finite interpreter, not emitted RTL.\par

\begin{proposition}[All-reader source lifetime]
Under the same assumptions, two simultaneously live source values cannot occupy the same scalar scratch address; a slot can be reused only after the last required declared consumer has read the previous occupant.
\end{proposition}
\noindent\emph{Proof sketch.} The live-address map is initially empty. Every admitted commit checks vacancy before adding a binding; only the read completing $\mathrm{Rd}(u)=\operatorname{Use}(u)$ releases it. Induction preserves single occupancy of each slot. This is not a physical BRAM banking, port-concurrency, or clock-domain proof.\par

For one fixed serialized source event order, a scalar value occupies its slot from commit through the last required read (Figure~\ref{fig:fanout}(b)). The minimum number of equal-sized scalar slots equals the maximum overlap of these fixed-order intervals. This is a standard interval-coloring property, not a novel theorem; the compiler contribution is the production of the correct bounded intervals from typed model/source events and checking addresses against them. The exact interval bound changes under a hypothetical alternative first-in-place-MAC lifetime convention; this sensitivity is quantified in Section~\ref{sec:res-reuse}.

\subsection{Value safety and issue-order conformance}
\label{sec:issue-order}
Let $\rho=(e_0,\ldots,e_{m-1})$ be the observed finite source event sequence, let $V_{\mathrm{adm}}\subseteq V$ be the admitted operators, and let $\mathrm{Iss}_v$ denote the admitted set of logical issue tokens for operator $v\in V_{\mathrm{adm}}$. For an issue token $i\in\mathrm{Iss}_v$, the lowering records an expected spatial owner $o_{\Phi_v}(i)$ and a precedence relation $i\prec_{\Phi_v}j$ whenever the mapping requires token $i$ to precede token $j$ in the serialized source order. These are \emph{source} relations: they do not assert an achieved initiation interval or a clock cycle assignment.

An issue token here is the unique declared occurrence of an admitted contribution or read belonging to operator $v$; it is not a fourth event type or a machine cycle. Define $\pi_v(\rho)$ as the projection of the trace onto operator $v$'s issue tokens, including their reported owners. A token is identified by its event label together with its occurrence index, so each token has exactly one position; let $\operatorname{pos}_{\pi_v(\rho)}(i)$ denote that position in the projection. We use the following bounded conformance predicate:
\begin{equation}
\begin{aligned}
\operatorname{IssueConform}(\rho,\Phi)\Leftrightarrow\forall v\in V_{\mathrm{adm}}:\,
&\operatorname{Tokens}(\pi_v(\rho))=\mathrm{Iss}_v
\wedge
\forall i\in\mathrm{Iss}_v:\operatorname{owner}_\rho(i)=o_{\Phi_v}(i)\\
&\wedge
\forall\, i\prec_{\Phi_v}j:\operatorname{pos}_{\pi_v(\rho)}(i)<\operatorname{pos}_{\pi_v(\rho)}(j).
\end{aligned}
\label{eq:issue-conform}
\end{equation}
Here equality of token sets includes their prescribed multiplicities. In fully serialized schedules, $\prec_{\Phi_v}$ is the prescribed source order; when the admitted mapping leaves independent tokens unordered, the predicate does not impose an arbitrary total order. The bounded compiler checker builds the expected tokens and source order from the selected operator mapping, not from a physical schedule inferred by Vitis HLS.

The source contract is therefore
\begin{equation}
\operatorname{SourceContract}(\rho,\Phi)
=\operatorname{SafeValues}(\rho)\land\operatorname{IssueConform}(\rho,\Phi),
\label{eq:contract}
\end{equation}
where $\operatorname{SafeValues}(\rho)$ checks required contribution completion, unique declared reads and nonaliasing of simultaneously live scalar values. A program can satisfy value safety and preserve its output while violating $\operatorname{IssueConform}$: swapping otherwise safe reader issues is a counterexample whenever the corresponding precedence edge is required by the declared mapping. This construction states the property tested by the order mutants and shows that the checker is not merely another numerical comparison.

\subsection{Checking generated source}
\label{sec:generated-source}
An abstract certificate is not automatically a certificate for generated C++. For the bounded generated source family, we therefore instrument actual scratch loads and stores with a dynamic owner map and compare them against the source events and storage addresses. The invariant checked during host execution is that, after a committed write to address $a(u)$ and before its last required read, no different live value overwrites $a(u)$ and each read obtains the declared occupant. This matters because a mutation can change the \emph{actual} C++ memory address while leaving the printed source witness unchanged: a test that trusts the printed address would miss the mismatch, whereas the instrumented check observes it.

To test this distinction, we inject faults into generated C++ programs while retaining the original source witness: modified producer and consumer addresses, suppressed stores, and perturbed producer arithmetic. A checker that reads only the declared trace would overlook these changes to the operations the program performs. Section~\ref{sec:res-source} reports the outcomes.

\section{Policy-Independent Architecture Decisions}
\label{sec:decisions}

FPGAI exposes its legality checks through a decision interface that any policy can use. A complete source design state $S=(G,A,Y,L)$ contains the functional graph $G$, a request $A$ for each operator, an exchange/layout selection $Y$, and explicit source target limits $L$. A design action $a=(\mathsf{scope},\mathsf{target},\mathsf{field},\mathsf{value})$ edits one field of the request at a given scope, and the compiler returns a non-mutating transition outcome $\mathcal{T}(S,a)\in\{\reject,\unknown,\cert\}$.
For a successful transition, the compiler returns a typed next state together with the accepted source mapping; rejection leaves $S$ unchanged. The $\unknown$ result records a well-formed request for which the bounded contract cannot be established. Only $\cert$ is included in the admissible source action set. This classification concerns source semantics and is independent of hardware timing.

For a finite declared candidate catalog $C=(a_1,\ldots,a_n)$, the acceptance mask has entries $\mathcal{M}_{\src}(S,C)_i=\mathbf 1[\mathcal{T}(S,a_i)=\cert]$. Each entry is computed by the source compiler, so the mask has the same acceptance criteria as ordinary compilation. The interface does not depend on the policy that proposes the architecture.

To support such policies, the interface exposes a variable-size typed graph observation $\Omega(S)$ with operator/tensor identities in a structured schema, operator types, shapes, mapping/target attributes and source-domain properties. It does not expose raw tensor weights or any internal state of the policy that proposes edits. Supported observations preserve their public features under consistent source-node renaming and node/edge-list ordering. A structural hash invariant under those permutations is a \emph{fingerprint of available features}: relabelled copies of the same typed graph receive the same hash, but equal hashes do not prove isomorphism, and functionally equivalent models with different public structure are not identified. The decision interface is therefore usable by enumeration, a heuristic search or a human designer alike.

An immutable catalog can retain the typed next states of certified candidates, permitting subsequent selection without recompiling a previously evaluated action. However, constructing a catalog with $n$ candidates still invokes the compiler $n$ times. The trade-off between complete advance knowledge and demand-driven evaluation is therefore an empirical question, examined in Section~\ref{sec:res-decisions}.

\section{Evaluation}
\label{sec:method}
\label{sec:results}

The evaluation asks five questions: whether the source checks detect contract violations in generated programs (\S\ref{sec:res-source}); whether contract-preserving storage reuse can be materialized in generated C++ (\S\ref{sec:res-reuse}); how source memory choices translate into HLS resource estimates (\S\ref{sec:res-hls}); what the decision interface certifies and at what cost (\S\ref{sec:res-decisions}); and how independently selected operator mappings and clock requests affect synthesized and routed designs (\S\ref{sec:res-nn}, \S\ref{sec:pilot-route}). Section~\ref{sec:design} describes the evidence stages and studies; Sections~\ref{sec:res-source}--\ref{sec:pilot-route} each give the setup of one study and then its results.

\subsection{Evidence stages and study design}
\label{sec:design}
All studies use fixed, deliberately constructed families of models and architecture choices. Measurements come from five evidence stages, from source event interpretation to routed implementation, which we interpret separately because their assumptions and failure modes differ. Table~\ref{tab:ladder} states once what each stage can and cannot establish; unless a result states otherwise, it is bounded by the row of the stage that produced it. Table~\ref{tab:setup} lists the study populations and the stage at which each is measured.

\begin{table}[tbp]
\centering
\caption{Evidence stages used in this paper and the scope of the conclusions each supports.}
\label{tab:ladder}
\small
\renewcommand{\arraystretch}{1.15}
\setlength{\tabcolsep}{4pt}
\begin{tabularx}{\linewidth}{@{}>{\raggedright\arraybackslash}p{2.6cm}>{\raggedright\arraybackslash}X>{\raggedright\arraybackslash}X>{\raggedright\arraybackslash}p{1.45cm}@{}}
\toprule
Stage & Establishes & Does not establish & Results \\
\midrule
Source event interpretation & Acceptance of finite traces under the contract: completed contributions, all-reader lifetimes, issue order & Correctness for all graphs or inputs; behaviour of generated RTL & \S\ref{sec:res-source}, \S\ref{sec:res-decisions} \\
Instrumented host C++ & Numerical agreement and agreement of executed scratch addresses with declared events, for the executed inputs & An all-input proof; BRAM banking, memory ports or clock-domain behaviour & \S\ref{sec:res-source}, \S\ref{sec:res-reuse} \\
C simulation (Vitis HLS) & Numerical conformance of the HLS testbench within the stated tolerance & Timing, resources or latency & \S\ref{sec:res-hls}, \S\ref{sec:res-nn} \\
HLS synthesis & Estimated cycles, clock period and resources (BRAM18K, DSP, FF, LUT) under the recorded clock request & Routed resources, timing closure, or achieved latency & \S\ref{sec:res-hls}, \S\ref{sec:res-nn} \\
Routed out-of-context implementation & Setup slack, utilization and design-rule observations for the sampled clock periods & A qualified operating point or maximum frequency (design-rule checks were warning-bearing in \S\ref{sec:res-hls} and \S\ref{sec:pilot-route} and are not reported for the MNIST study; hold and constraint coverage were not established) & \S\ref{sec:res-nn}, \S\ref{sec:pilot-route} \\
Board execution & \emph{Not evaluated} & Any claim about measured latency, throughput, accuracy or energy on hardware & --- \\
\bottomrule
\end{tabularx}
\end{table}

\begin{table}[tbp]
\centering
\caption{Study populations, architectural interventions, and evidence criteria.}
\label{tab:setup}
\small
\renewcommand{\arraystretch}{1.15}
\setlength{\tabcolsep}{4pt}
\begin{tabularx}{\linewidth}{@{}>{\raggedright\arraybackslash}p{3.35cm}>{\raggedright\arraybackslash}X>{\raggedright\arraybackslash}p{4.65cm}@{}}
\toprule
Population and size & Comparison or intervention & Measurement stage \\
\midrule
Tensor semantics and generated source & Finite allocation oracles, event perturbations, and injected C++ memory and arithmetic faults & Separate event interpretation and host C++ execution \\
Memory layout: 32 designs & Two fanout graphs, four binary factors, 64 matched contrasts & Vitis HLS simulation and synthesis \\
Neural networks: 6 designs & Three functional topologies, each with scalar and independently mapped architectures & Vitis HLS simulation and synthesis \\
MNIST architectures: 8 designs & Four architecture mappings for each of an MLP and a CNN & Earlier out-of-context routed timing \\
Routed storage variants: 6 designs & Full/row storage under three requested clock periods & Routed setup slack, utilization and design rule checks \\
Decision interface: 54 transitions & Six prescribed changes; eight design edits for each of six graphs; 108 timed request conditions & Source compiler only; CPU time \\
\bottomrule
\end{tabularx}
\tablenote{HLS experiments used AMD Vitis HLS 2023.2. The storage factorial requested 8~ns with 1.5~ns uncertainty and a numerical tolerance of 0.01; the neural network study requested 10~ns with 1~ns uncertainty. Distinct source populations are not combined into a single hardware sample.}
\end{table}

The HLS reports are interpreted under their recorded clock requests and uncertainties. A design is included in a timing-conditioned synthesis comparison only when its estimated period satisfies the effective constraint. Resource and timing measurements are reported under the configurations recorded for each experiment, not under current software defaults. The source and hardware studies have separate recorded inputs, generated programs and tool reports, so results from different mappings or clock requests are never treated as repeated observations of one design. We report complete finite populations where available, including outcomes that fail the stated numerical or timing condition.

\subsection{Contract checks and fault injection}
\label{sec:res-source}
The source studies use static MatMul chains and fanout graphs with two to four readers, selected additions and activation stages. At the event level, five small fixed-order scalar-slot instances are compared with an independent exhaustive allocator; 25 selected invalid event sequences test premature reads, incomplete accumulation, owner or issue-order errors and live-address overlap; and 133 canonical and mutated traces are run through a second, independently implemented interpreter. Both interpreters use the same static graph specification, so their agreement tests implementation consistency rather than an independent specification. At the program level, six graph instances each have one unmodified instrumented host program and 36 deliberately altered C++ programs. Eight of the nine mutation families perturb scratch stores and loads (producer, reader, Add and final-activation accesses, including one suppressed store); the ninth perturbs producer arithmetic. A mutant that fails to compile is not credited as a detection. In total, 222 host programs were executed: six baselines and 216 mutants.

\begin{table}[tbp]
\centering
\caption{Source-level contract checks against independent references and mutated generated programs.}
\label{tab:source-contract-results}
\small
\renewcommand{\arraystretch}{1.15}
\setlength{\tabcolsep}{4.3pt}
\begin{tabularx}{\linewidth}{@{}>{\raggedright\arraybackslash}p{3.40cm}>{\raggedright\arraybackslash}X>{\raggedright\arraybackslash}p{2.18cm}@{}}
\toprule
Verification property & Experimental reference or perturbation & Observed result \\
\midrule
Scalar storage optimality & Independent exhaustive allocator for five source schedules & 5/5 agreement \\
Event contract violations & Twenty-five specified invalid event sequences & 25/25 rejected \\
Event interpreter agreement & 133 original and perturbed finite traces & 133/133 agreement \\
Emitted source baseline & Six unmodified instrumented C++ programs & 6/6 accepted \\
Memory-operation mutants & 32 altered scratch loads or stores for each of six programs & 192/192 detected \\
Arithmetic mutants & 4 perturbed producer computations for each of six programs & 24/24 detected \\
\bottomrule
\end{tabularx}
\tablenote{Runtime shadow instrumentation made 192 detections and the source checker 24. The fault classes comprise 192 memory-operation and 24 arithmetic variants; a per-mutant cross-tabulation of detector against fault class is not available. All instances were deliberately constructed rather than randomly sampled.}
\end{table}

Table~\ref{tab:source-contract-results} summarizes the outcomes. All six unmodified programs passed, and the checker rejected all 216 altered programs. Dynamic address shadowing accounts for 192 detections and the source checker for 24, although the aggregate does not establish a per-mutant correspondence between detector and fault family. The address mutants are important because they can preserve the declared source event while changing the scratch location accessed by C++. Observing those operations allows the check to distinguish a faithful trace from a program whose actual memory behavior disagrees with it.

At the event level, the two interpreters agreed on all 133 trace variants, including adverse reorderings. In the five small instances the exhaustive slot reference matched the compiler's fixed-order allocation, and the 25 invalid event sequences were rejected with their expected source reasons. This supports the implementation of the bounded obligations described in Eq.~\eqref{eq:issue-conform}.

\subsection{Source storage reuse}
\label{sec:res-reuse}
For a fixed serialized source order, each scalar value occupies an interval from its commit to its last required read, and the minimum number of unit slots is the classical maximum-overlap bound (Section~\ref{sec:semantics}). We test whether an allocation satisfying the finite source obligations can be materialized in generated C++ without losing the matched output and access witnesses. The bounded graph family and its canonical events are held fixed over 54 configurations that vary two to four readers and scalar or mixed operator mappings; these are variants of one bounded graph family, not independent applications. Each configuration is generated with disjoint scratch storage and with fixed-order per-element reuse, giving 108 GCC compilations and executions against matched inputs. We also evaluate whole-tensor contiguous layouts, in which a tensor's elements occupy a single interval and consecutive addresses, through 36 finite exact allocation problems; the algorithmic optimum serves as a source storage comparator.

All programs satisfied the source access and numerical checks (Table~\ref{tab:c1-source-effect}). Reuse reduced source scratch demand in every admitted configuration, with a median within-program reduction of 50\% and a median saving of 15.5 scalar source slots. Across the distinct programs the recorded capacities summed to 1,999 disjoint versus 1,009 reused slots; these sums are descriptive of separate examples and are not the memory capacity of one deployable accelerator. The largest observed final and intermediate numerical errors were $2.38\times 10^{-7}$ and $2.41\times 10^{-7}$, respectively. The per-element reuse allocator was designed to reduce source slots, so these positive contrasts principally test successful materialization and source conformance rather than a surprising superiority result over independently optimized allocators.

\begin{table}[tbp]
\centering
\caption{Source scratch-slot reduction in the separately executed GCC fanout study. Medians summarize nine fixed profiles in each stratum.}
\label{tab:c1-source-effect}
\small
\setlength{\tabcolsep}{5pt}
\begin{tabularx}{\linewidth}{@{}crrr@{}}
\toprule
Reader mapping & Readers & Median slots saved & Median reduction \\
\midrule
Scalar & 2 & 14 & 45.5\% \\
Mixed $\Phi$ & 2 & 12 & 50.0\% \\
Scalar & 3 & 14 & 50.0\% \\
Mixed $\Phi$ & 3 & 18 & 47.1\% \\
Scalar & 4 & 24 & 50.0\% \\
Mixed $\Phi$ & 4 & 32 & 50.0\% \\
\bottomrule
\end{tabularx}
\tablenote{Unit slots refer to scalar scratch allocation in emitted host source. The selected per-element reuse algorithm is deliberately intended to save slots.}
\end{table}

For 27 paired operator mappings, committed-value to last-reader accounting yielded 18 smaller scalar scratch peaks and nine ties. Under a hypothetical convention in which the first multiply--accumulate is performed in place, the same 27 comparisons yielded \emph{zero} reductions. The choice of lifetime endpoint is therefore part of the modeled source semantics and not an innocuous accounting detail. For whole-tensor contiguous layouts, the exact allocation analysis solved 36 of 36 fixed source problems; 12 optima improved on a feasible greedy first-fit placement.

\subsection{Memory allocation and synthesis}
\label{sec:res-hls}
The downstream HLS study is a complete $2\times 2^4$ design over two shared tensor graph families and four binary source factors: storage layout, address expression, requested memory binding, and array padding. The outcome is the HLS-estimated BRAM18K count. Each of the 64 planned one-factor comparisons is evaluated only when both of its designs meet the effective clock criterion.

\begin{table}[tbp]
\centering
\caption{Effects of source memory interventions on HLS estimated BRAM18K consumption. Each difference is relative to its matched control.}
\label{tab:hls-factorial}
\small
\renewcommand{\arraystretch}{1.16}
\setlength{\tabcolsep}{3.5pt}
\begin{tabularx}{\linewidth}{@{}Xrrrrr@{}}
\toprule
Contrast population & $n$ & $\Delta<0$ & $\Delta=0$ & $\Delta>0$ & Ineligible \\
\midrule
All factorial contrasts & 64 & 2 & 47 & 8 & 7 \\
Address representation only & 16 & 0 & 14 & 0 & 2 \\
\bottomrule
\end{tabularx}
\tablenote{$\Delta$ is the intervention minus control resource estimate. Of 57 timing-eligible contrasts, 3.5\% decrease, 82.5\% tie, and 14.0\% increase. Address representation is a subset of the 64 contrasts, not an additional population. Eligibility required both designs of a contrast to satisfy the effective 6.5~ns HLS timing budget.}
\end{table}

All 32 designs passed C simulation, and 30 met the declared effective HLS timing criterion, leaving 57 of the 64 comparisons eligible (Table~\ref{tab:hls-factorial}). The eligible results comprise two reductions, 47 ties and eight increases. Both reductions occur in the four-reader source graph; none occurred in the qualified two-reader comparisons. In the eligible address expression contrasts, the HLS BRAM estimate was unchanged in all 14 pairs even though the generated Verilog's static module hierarchy could differ. Two address selection cases that failed the effective HLS timing condition are not treated as resource ties. No run was repeated to improve this outcome.

Six older matched out-of-context Vivado comparisons likewise reported tied routed BRAM usage. They are kept separate because their design-rule checks were warning-bearing and their HLS clock protocol differs, so these are \emph{descriptive} ties that cannot be pooled with the 32-design HLS factorial. These outcomes show a substantive translation boundary: changing the modeled source lifetime, array layout or address expression often does not change the block memory estimate made by the HLS tool. Potential mechanisms include memory inference, binding, array structure and the available port organization; isolating the cause would require independently qualified netlist and port analysis.

\subsection{Architecture decisions}
\label{sec:res-decisions}
The decision interface of Section~\ref{sec:decisions} receives a functional graph, architecture mapping, exchange layout and explicit source constraints. One population has six prescribed changes over two bounded operator domains; another has eight complete design edits for each of six graphs, giving 48 compiler transitions. Every candidate is evaluated by the ordinary compiler, and we record rejected, certified and source-admitted but uncertified outcomes. No search policy is evaluated, and search quality is not compared.

\begin{table}[tbp]
\centering
\caption{Source contract outcomes for fixed architecture candidate populations.}
\label{tab:decision-results}
\small
\renewcommand{\arraystretch}{1.14}
\setlength{\tabcolsep}{3.6pt}
\begin{tabularx}{\linewidth}{@{}Xrrrr@{}}
\toprule
Functional graph population & Proposals & Certified & Rejected & Uncertified \\
\midrule
Two bounded operator domains & 6 & 3 & 2 & 1 \\
Six chain and fanout graphs & 48 & 21 & 24 & 3 \\
\bottomrule
\end{tabularx}
\tablenote{Certification refers only to the supported source-level tensor and issue-order contract. Evaluating 48 proposals required 48 compiler transitions; selecting an already certified state required no further transition.}
\end{table}

Table~\ref{tab:decision-results} reports the classification outcomes. The larger catalog spans three matrix-product chain depths and fanout with two, three and four readers. Its 48 candidates yielded 21 certified, 24 rejected and three admitted but uncertified states; uncertified actions are excluded from the conservative acceptance mask. The catalog retained source-bound typed next states, so selecting an already certified member required no \emph{additional} source compilation after the 48 initial checks. This demonstrates consistency of source action classification and avoidance of redundant recompilation \emph{after} a completed screen. It does not demonstrate a benefit for any search policy, and the CPU-cost study below finds that eager masking is slower than lazy caching under the measured certified-request workload.

\begin{figure}[tbp]
\centering
\begin{tikzpicture}
\begin{groupplot}[paperplot,group style={group size=2 by 1,horizontal sep=\plotscale*1.9cm},
  width=\plotscale*7.3cm,height=5.0cm,xmode=log,log basis x=2,ymode=log,
  xtick={1,8,32},xticklabels={1,8,32},ytick={10,30,100,300},yticklabels={10,30,100,300},
  xmin=0.75,xmax=70,ymin=7,ymax=450,xlabel={Requests in stream},ylabel={Median time (ms)}]
\nextgroupplot[title={(a) Repeated action}]
\addplot[color=verC,mark=square*] coordinates {(1,9.24)(8,73.12)(32,293.07)} node[pos=1,anchor=west,font=\sffamily\scriptsize,xshift=2pt]{Direct};
\addplot[color=lowC,mark=triangle*] coordinates {(1,36.83)(8,38.25)(32,42.56)} node[pos=1,anchor=west,font=\sffamily\scriptsize,xshift=2pt]{Eager};
\addplot[color=funcC,mark=*] coordinates {(1,9.36)(8,9.90)(32,12.25)} node[pos=1,anchor=west,font=\sffamily\scriptsize,xshift=2pt]{Lazy};
\nextgroupplot[title={(b) Cycling actions}]
\addplot[color=verC,mark=square*] coordinates {(1,9.19)(8,72.55)(32,290.61)} node[pos=1,anchor=west,font=\sffamily\scriptsize,xshift=2pt]{Direct};
\addplot[color=lowC,mark=triangle*] coordinates {(1,37.25)(8,38.42)(32,43.03)} node[pos=1,anchor=west,font=\sffamily\scriptsize,xshift=2pt,yshift=3pt]{Eager};
\addplot[color=funcC,mark=*] coordinates {(1,9.30)(8,33.68)(32,36.26)} node[pos=1,anchor=west,font=\sffamily\scriptsize,xshift=2pt,yshift=-3pt]{Lazy};
\end{groupplot}
\end{tikzpicture}
\caption{Median compiler evaluation time for direct compilation, lazy caching and eager full-catalog construction under (a)~repeated and (b)~cycling streams of certified source-level architecture requests (log--log axes; six graph sets, three seeds, two request patterns). The initial 48-call eligibility check is excluded from all timed methods. Exact values are listed in Table~\ref{tab:c2-screening-cost} (Appendix~\ref{app:data}).}
\label{fig:screening}
\Description{Two log-log line charts of median compiler time against the number of requests (1, 8, 32) for direct, eager and lazy strategies; direct time grows linearly to about 290 ms, eager stays near 40 ms, and lazy stays lowest at 10 to 36 ms.}
\end{figure}
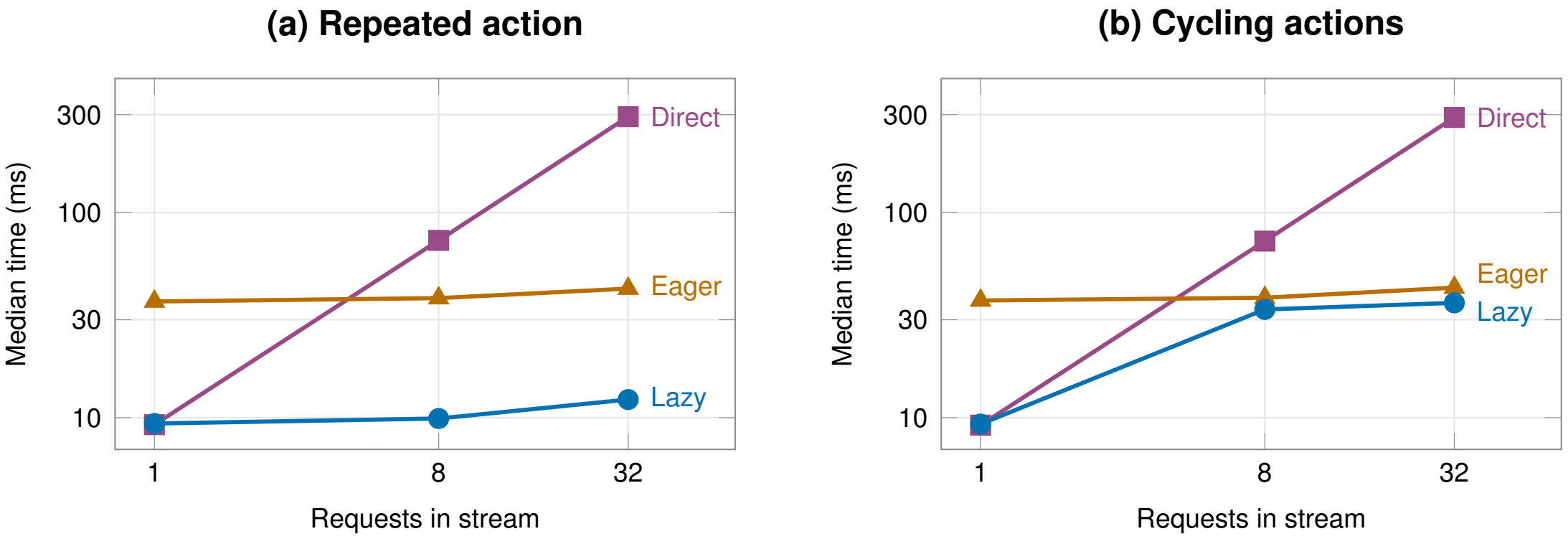

The policy-independent interface was also evaluated in a separate, source-only CPU-cost study using direct compilation, on-demand lazy caching and eager full-catalog construction (Figure~\ref{fig:screening}). For six fixed graph sets, multiple deterministic seeds and request patterns produced 108 paired workload conditions, including repeated and cycling requests. Eager preparation lost to lazy caching in every measured paired condition; over the full repeated study, direct, eager and lazy methods performed 1,476, 864 and 198 compiler transitions, respectively. Eligibility checking was accounted for separately, and each request referenced an action already known to be certified. For this workload, eager compilation offers no CPU-time advantage over lazy caching. It nevertheless provides the status of actions that were never requested, a property whose possible value in exploration is not measured here. Results from repeated conditions on the same fixed graph family are correlated and are interpreted descriptively.

\subsection{Independently mapped neural networks}
\label{sec:res-nn}
The network study comprises a convolution--pooling--dense topology, a strided-convolution--dense topology, and a two-convolution--Softmax topology, each under scalar and independently assigned operator mappings. Their workloads use the same synthetic parameters within matched controls and treatments. The study includes C simulation and HLS synthesis but no matched clean-DRC routed results. Its effective period is 9~ns, obtained from a requested 10~ns period with 1~ns explicit uncertainty.

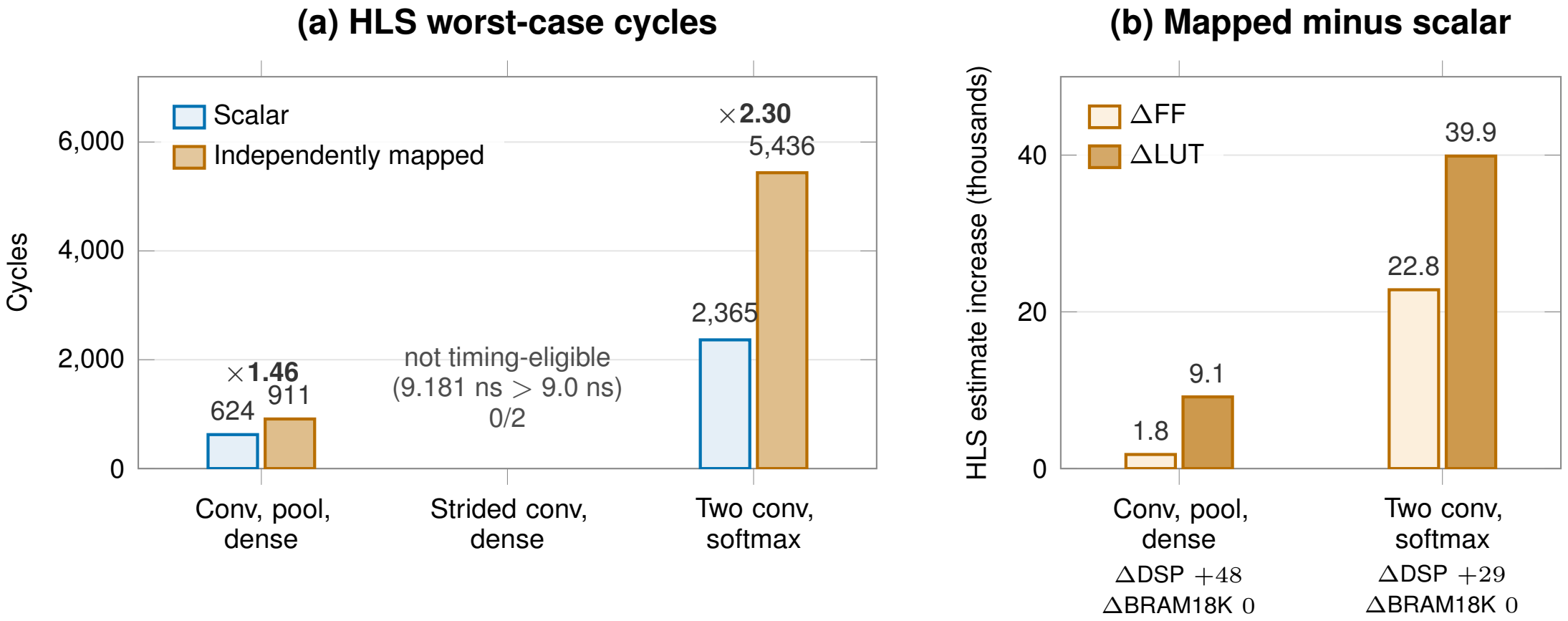
\begin{figure}[tbp]
\centering
\begin{tikzpicture}
\begin{groupplot}[paperplot,group style={group size=2 by 1,horizontal sep=\plotscale*1.7cm},height=5.2cm,ybar,area legend,
  nodes near coords={\pgfmathprintnumber[assume math mode=true]{\pgfplotspointmeta}},
  legend image code/.code={\fill[#1,draw] (0cm,-0.1cm) rectangle (0.28cm,0.1cm);},
  symbolic x coords={cpd,scd,ccs},xtick={cpd,scd,ccs},enlarge x limits=0.25,ymin=0,
  xticklabel style={align=center,text width=\plotscale*2.1cm},xmajorgrids=false]
\nextgroupplot[title={(a) HLS worst-case cycles},width=\plotscale*8.4cm,bar width=\plotscale*13pt,ymax=7200,
  ylabel={Cycles},xticklabels={{Conv, pool,\\dense},{Strided conv,\\dense},{Two conv,\\softmax}},
  nodes near coords style={font=\sffamily\scriptsize,text=black!80},
  legend style={at={(0.03,0.97)},anchor=north west}]
\addplot[draw=funcC,fill=funcF,line width=0.8pt] coordinates {(cpd,624)(ccs,2365)};
\addplot[draw=lowC,fill=lowC!45,line width=0.8pt] coordinates {(cpd,911)(ccs,5436)};
\legend{Scalar,Independently mapped}
\node[font=\sffamily\scriptsize,text=black!70,align=center] at (axis cs:scd,1500) {not timing-eligible\\(9.181~ns $>$ 9.0~ns)\\0/2};
\node[font=\sffamily\scriptsize\bfseries,text=black!80] at (axis cs:cpd,1750) {$\times$1.46};
\node[font=\sffamily\scriptsize\bfseries,text=black!80] at (axis cs:ccs,6500) {$\times$2.30};
\nextgroupplot[title={(b) Mapped minus scalar},width=\plotscale*6.2cm,bar width=\plotscale*13pt,ymax=50,
  symbolic x coords={cpd,ccs},xtick={cpd,ccs},enlarge x limits=0.45,ylabel={HLS estimate increase (thousands)},
  xticklabels={{Conv, pool,\\dense\\[1pt]{\tiny $\Delta$DSP $+48$}\\{\tiny $\Delta$BRAM18K $0$}},{Two conv,\\softmax\\[1pt]{\tiny $\Delta$DSP $+29$}\\{\tiny $\Delta$BRAM18K $0$}}},
  legend style={at={(0.03,0.97)},anchor=north west},
  nodes near coords style={font=\sffamily\scriptsize,text=black!80,/pgf/number format/.cd,fixed,precision=1}]
\addplot[draw=lowC,fill=lowF,line width=0.8pt] coordinates {(cpd,1.796)(ccs,22.817)};
\addplot[draw=lowC,fill=lowC!70,line width=0.8pt] coordinates {(cpd,9.146)(ccs,39.878)};
\legend{$\Delta$FF,$\Delta$LUT}
\end{groupplot}
\end{tikzpicture}
\caption{Matched neural network designs under scalar and independently assigned operator mappings. All six designs passed numerical C simulation; eligibility requires the HLS-estimated period to meet the 9.0~ns effective budget, which both strided-convolution designs missed. (a)~HLS-estimated worst-case cycles and the mapped/scalar ratio. (b)~Increase in HLS resource estimates for the two eligible pairs; exact values are $+1{,}796$/$+9{,}146$ and $+22{,}817$/$+39{,}878$ FF/LUT.}
\label{fig:nn-hls}
\Description{Two bar charts: (a) HLS worst-case cycles for scalar and independently mapped designs of three networks, with the strided-convolution pair marked not timing-eligible and ratios 1.46 and 2.30 for the others; (b) increases in flip-flops and LUTs for the two eligible pairs, with DSP increases of 48 and 29 and no BRAM change.}
\end{figure}

All six designs passed their numerical C simulation, and four met the effective period (Figure~\ref{fig:nn-hls}). Both strided-convolution variants had an estimated period of 9.181~ns and were therefore 0.181~ns beyond qualification. The remaining two pairs permit matched resource and cycle comparisons. Their nonuniform mappings increase worst-case cycles by factors of $911/624=1.46$ and $5436/2365=2.30$ and also increase estimated DSP, FF and LUT use. Estimated BRAM18K is unchanged in both pairs. These are deliberately chosen independent operator mappings rather than optimized Pareto points, and no performance advantage for them is inferred.

A separate, earlier MNIST \cite{lecun1998} MLP and CNN comparison records eight out-of-context routed timing observations (Table~\ref{tab:routed-wns}). Full device, constraint, report and source records for this earlier study are not available, so we report its WNS and source-equivalence observations as context only and do not use them for comparison with the other studies.

\begin{table}[tbp]
\centering
\caption{Reported worst negative slack for earlier routed MNIST accelerator variants (ns).}
\label{tab:routed-wns}
\small
\renewcommand{\arraystretch}{1.15}
\setlength{\tabcolsep}{4pt}
\begin{tabularx}{\linewidth}{@{}Xrrrr@{}}
\toprule
Model & Scalar & Replication & PE parallelism & SIMD \\
\midrule
CNN & +0.453 & +1.069 & +0.976 & +0.453 \\
MLP & +0.342 & +0.281 & +0.281 & +0.379 \\
\bottomrule
\end{tabularx}
\tablenote{WNS is routed setup slack; positive values indicate that the study's timing constraint was met. These previously reported out-of-context results form a separate study; complete target, constraint and raw resource metadata for them are not available.}
\end{table}

These MNIST implementations also reveal architecture aliasing after lowering. Two pairs with different generated HLS sources yielded identical RTL files and identical routed results, while another pair had matching selected synthesis estimates but different routed slack. Architectural distinctions at the source level can therefore disappear or change significance after synthesis.

\subsection{Timing and hardware resources}
\label{sec:pilot-route}
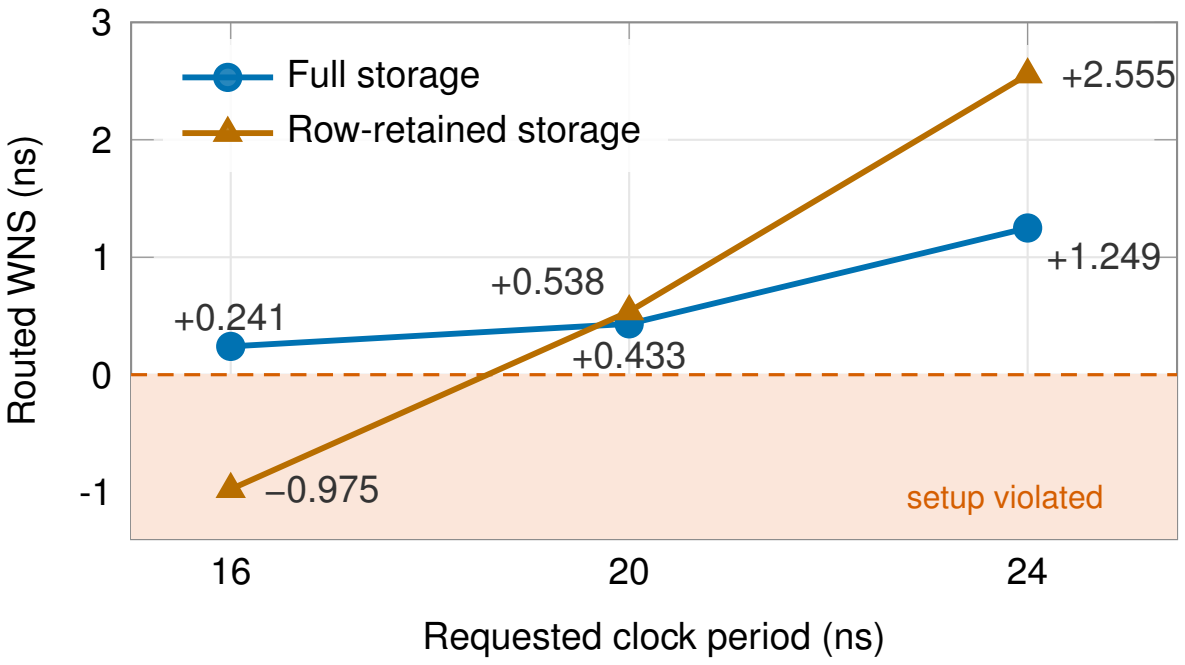
\begin{figure}[tbp]
\centering
\begin{tikzpicture}
\begin{axis}[paperplot,width=\plotscale*8.5cm,height=5.0cm,xtick={16,20,24},xmin=15,xmax=25.5,ymin=-1.4,ymax=3.0,
  xlabel={Requested clock period (ns)},ylabel={Routed WNS (ns)},
  legend style={at={(0.03,0.97)},anchor=north west}]
\fill[failF] (axis cs:15,-1.4) rectangle (axis cs:25.5,0);
\draw[failC,densely dashed,line width=0.6pt] (axis cs:15,0) -- (axis cs:25.5,0);
\node[font=\sffamily\tiny,text=failC,anchor=south west] at (axis cs:22.6,-1.35) {setup violated};
\addplot[color=funcC,mark=*] coordinates {(16,0.241)(20,0.433)(24,1.249)};
\addplot[color=lowC,mark=triangle*] coordinates {(16,-0.975)(20,0.538)(24,2.555)};
\begin{scope}[every node/.style={font=\sffamily\scriptsize,text=black!80,inner sep=1.5pt}]
\node[anchor=south] at (axis cs:16,0.30) {+0.241};
\node[anchor=north] at (axis cs:20,0.36) {+0.433};
\node[anchor=south east] at (axis cs:19.85,0.60) {+0.538};
\node[anchor=north west] at (axis cs:24.1,1.20) {+1.249};
\node[anchor=west] at (axis cs:24.25,2.555) {+2.555};
\node[anchor=west] at (axis cs:16.25,-0.975) {\textminus0.975};
\end{scope}
\legend{Full storage,Row-retained storage}
\end{axis}
\end{tikzpicture}
\caption{Routed worst negative setup slack for full and row-retained storage implementations of the same HLS-generated RTL under three requested clock periods. Design-rule findings were present in every case (74 for full, 71 for row storage, including DSP-related advisories), so no point is a qualified operating point.}
\label{fig:clock-sweep}
\Description{Line chart of routed worst negative slack against requested clock periods of 16, 20 and 24 ns for full and row-retained storage; both are positive at 20 and 24 ns, and row-retained storage is negative at 16 ns.}
\end{figure}

We also examined the sensitivity of two matched storage implementations to the requested clock period. Full intermediate storage and row-retained storage were routed under three clock constraints using the same HLS-generated RTL. Figure~\ref{fig:clock-sweep} reports the resulting worst negative setup slack and design-rule observations. The route changes isolate the effect of clock constraints on the original RTL; they do not change the HLS schedule.

At the two jointly setup-feasible periods, the routed utilization in this pilot was full storage: 7 BRAM, 24 DSP, 1,283 LUT, 883 FF; row storage: 4 BRAM, 21 DSP, 1,709 LUT, 1,022 FF. These are descriptive, warning-bearing observations on one graph and placement context. They exhibit the expected possible trade-off: fewer reported memory/DSP primitives accompany more LUTs and flip-flops in the row variant.

Both implementations satisfy the reported setup constraint at 20 and 24~ns, whereas the row-retained design fails at 16~ns. These observations do not define the maximum operating frequency: the experiments sampled only three periods and the reported design-rule checks were not clean.

It is also insufficient to compare the reported HLS cycle counts after multiplying them by an arbitrary routed clock request. Hardware latency depends on the actual realized schedule and a feasible operating period for that implementation. A comparison of cycles without clock feasibility can reverse the apparent ranking of implementations.

Together, these experiments distinguish properties of the source contract from properties obtained after synthesis. The source checks discriminate the selected memory and ordering violations, whereas the measured synthesis and routed outcomes show that a legal mapping and a smaller scratch allocation are not sufficient to predict hardware resource use or latency.

\section{Related Work}
\label{sec:related}

FINN, FINN-R, hls4ml, DNNWeaver, fpgaConvNet, DNNBuilder, Angel-Eye, DNNExplorer and AutoDNNchip provide hardware specialization and design choices for neural networks \cite{finn2017,finnr2018,hls4ml2018,hls4mlcnn2021,dnnweaver2016,fpgaconvnet2016,dnnbuilder2018,angeleye2018,dnnexplorer2020,autodnnchip2020}. Operator-specific tiling, folding and precision control are established techniques. The present source contract is not proposed as a replacement for those optimization methods.

Halide, TVM, HeteroCL, Spatial, Timeloop, MAESTRO, AutoSA and higher-level HLS compilers demonstrate extensive prior work on algorithm schedule separation and spatial temporal mappings \cite{halide2013,tvm2018,heterocl2019,spatial2018,timeloop2019,maestro2019,autosa2021,pluto2008,scalehls2022,hida2024,mlir2021,calyx2021}. Allo is especially relevant: it provides composable accelerator customization and type-safe integration, and its ecosystem contains source transformation equivalence checking \cite{allo2024}. Dahlia and Filament use type systems to rule out conflicting memory accesses and timing hazards, while StreamTensor, CODO and ST-Flow address hardware dataflow and memory or stream organization \cite{dahlia2020,filament2023,streamtensor2025,codo2026,stflow2026}. Given these contributions, general memory safety, verification, and temporal scheduling are not claimed as novel to FPGAI. Table~\ref{tab:related} positions FPGAI against the closest systems by what they take as input, what architecture they let the user control, and how they establish correctness.

\begin{table}[tbp]
\centering
\caption{Comparison with closely related systems, as described in their publications.}
\label{tab:related}
\small
\renewcommand{\arraystretch}{1.15}
\setlength{\tabcolsep}{4pt}
\begin{tabularx}{\linewidth}{@{}>{\raggedright\arraybackslash}p{1.75cm}>{\raggedright\arraybackslash}p{2.7cm}>{\raggedright\arraybackslash}X>{\raggedright\arraybackslash}X@{}}
\toprule
System & Input & Architecture control & How correctness is established \\
\midrule
FINN \cite{finn2017,finnr2018} & Quantized neural networks & Per-layer folding (PE and SIMD) of a streaming dataflow architecture & Numerical comparison with a reference through software and RTL simulation \\
hls4ml \cite{hls4ml2018,hls4mlcnn2021} & Trained neural networks & Per-layer precision and reuse factor & Numerical comparison with a reference model \\
Allo \cite{allo2024} & Python-embedded accelerator kernels & Composable per-kernel customizations of schedule, memory and data type & Type-safe composition; equivalence checking of source transformations \\
Dahlia \cite{dahlia2020} & Imperative HLS programs & Memory banking and unrolling & Affine type system that rejects conflicting memory accesses \\
Filament \cite{filament2023} & Hardware modules with timeline types & Pipelined module composition & Type system that rules out timing hazards \\
FPGAI (this work) & Neural network operator graphs & Per-operator space--time mapping $\Phi_v$: precision, tiling, replicas, PEs, SIMD lanes, folding, pipelining & Executable tensor contracts for multi-reader lifetime and issue order, checked on finite traces and in instrumented generated C++ \\
\bottomrule
\end{tabularx}
\tablenote{Entries summarize the primary mechanism each publication describes; they are not an exhaustive feature comparison. A matched experimental comparison is discussed below.}
\end{table}

FPGAI focuses on the relationship among a particular operator mapping, the lifetime of tensor values shared by several consumers, and the addresses exercised by generated source code. Compositional verification and schedule typing have substantial prior art, particularly in Allo and timeline-typed hardware systems, so the present work should be read as an experimentally characterized realization of architecture-dependent tensor ownership and source-access contracts, rather than as a claim that checking producer--consumer ordering originated with FPGAI. The current results characterize this combination within the supported finite language. Because of the semantic overlap with Allo and other composition-oriented systems, a direct comparison on matched representable programs is needed to determine how these contract formulations differ in expressiveness or diagnostics, and before attributing uniqueness to this combination.

CompilerGym provides a general foundation for coupling compiler transformations to external optimization policies \cite{compilergym2022}. The FPGAI interface is narrower: a requested architecture is evaluated by the ordinary source compiler and receives a conservative contract status with a typed next-state receipt. Cached results can avoid repeated transitions, although full candidate enumeration remains computationally expensive. The results concern the semantics and cost of that interface rather than the performance of a trained optimization agent.

\section{Discussion}
\label{sec:discussion}
\paragraph{Executable interpretation of architecture}
The experiments clarify what it means for an architecture request to have an executable interpretation. A source program can produce the expected numerical output while issuing otherwise safe operations in an order inconsistent with its selected mapping. Conversely, a witness trace can remain unchanged while an emitted memory access is redirected to a different address. FPGAI represents these as different failures: ordering conformance is defined over mapped issue tokens, whereas value safety is checked against the live scratch occupant. The fault injection results show that the latter distinction can be observed in generated C++ within the admitted static graph family.

\paragraph{Source correctness versus implementation cost}
The storage experiments reveal an important separation between semantic correctness and implementation cost. The source allocator realizes shorter lifetimes and reduces scalar scratch allocation in the studied fanout programs. Yet the majority of eligible HLS comparisons retain identical block memory estimates, and the neural network mappings can increase synthesis resource demand and cycle count. The physical comparison is similarly qualified by timing: both storage implementations meet reported setup slack at some sampled clock periods, but the design-rule findings prevent their treatment as fully qualified operating points. These are substantive negative and mixed results, not merely failures to optimize a parameter. A hardware comparison between mappings requires both numerical conformance and a clock period supported by routing, hold, and design-rule checks; only then can execution time be interpreted as a physically feasible quantity.

The architecture decision interface exposes a related trade-off between information and cost. Advance certification provides the complete status of a finite action catalog and allows immediate reuse of certified next states. For repeated requests already known to be certified, however, lazy caching gives the same selected outcomes with fewer compiler transitions and lower measured CPU time. The interface's contribution is therefore an explicit, reusable semantic decision boundary, not an acceleration of the search procedure evaluated here. Because the interface exposes typed observations and a conservative action mask, it can serve as an environment for learned architecture search; training such a policy and comparing it with heuristic search, including the cost of per-step masking, is left to future work.

\paragraph{Limitations} The source contract has a precise boundary. The proofs assume complete, finite production and consumption sets; the corresponding interpreter does not model BRAM port arbitration or the pipeline schedule of an implemented circuit. The event interpreter and its independent reimplementation share one graph specification, so the formal propositions describe the interpreter's accepted traces; the experiments test their realization in emitted source, not a general refinement theorem for arbitrary RTL circuits. Numerical and memory-access checks on selected emitted programs establish empirical conformance, not an all-input proof. Likewise, the fixed synthetic graph populations do not constitute a random sample of neural networks. The inferred memory and routing behavior is specific to the reported synthesis configurations. These limits matter when interpreting the otherwise consistent source-level observations. Recurrent models, whose loop-carried state violates the acyclicity assumption, would require extending the contracts with a time index and inductive lifetime obligations.

\section{Software and Artifact Availability}
\label{sec:artifact}
FPGAI is publicly accessible as a research compiler at \url{https://github.com/umutcanaltin/fpgai_compiler}. The repository provides installation instructions, architecture configurations, a command-line compiler, and reproducible source-generation examples for supported neural networks. The Python source-generation workflow can be executed independently of vendor synthesis tools. Native C simulation, synthesis, and implementation require the applicable AMD toolchain. These facilities make the compiler available for examining the source-level mechanisms and carrying out the research workflows described in this article.

The source is publicly viewable and the documented compiler workflow can be installed and exercised in supported research environments. The repository includes the Creative Commons Attribution–NonCommercial 4.0 International (CC BY-NC 4.0) licence for material that the relevant rights holders are authorised to license. The licence permits noncommercial sharing and adaptation subject to its conditions, while commercial uses requiring copyright permission require separate authorisation. The reported investigations are tied to fixed generated sources and recorded tool settings. Experimental source packages and vendor reports are maintained separately from the public software tree; each generated program and outcome file is recorded with its source revision and hash.

\section{Conclusion}
FPGAI links architecture-aware compilation to an executable interpretation of tensor readiness, source operation order, and scratch storage lifetime. The same operator mapping determines the obligations checked by the source interpreter and by instrumentation of generated C++ accesses. The evaluated matrix-product graphs and fanouts show that these checks can discriminate the selected memory and arithmetic faults and preserve numerical behavior under source storage reuse.

The synthesis results also show that source legality does not imply physical efficiency. Inferred block memory often remains unchanged after source reuse, and independently selected operator mappings can require additional logic and cycles. The policy-independent decision interface gives the compiler's finite legality checks a reusable form, with a measurable cost for complete screening. The findings place executable source contracts within an architecture-aware compiler while making clear that circuit timing and resource efficiency are distinct properties of the realized hardware.

\section*{Acknowledgements}
This publication is part of the project Dutch Brain Interface Initiative (DBI2) with Project No. 024.005.022 of the research programme Gravitation which is (partly) financed by the Dutch Research Council (NWO).

\appendix
\section{Plotted data}
\label{app:data}
\begin{table}[h]
\centering
\caption{Median compiler evaluation time in milliseconds under repeated and cycling source-level architecture requests (data for Figure~\ref{fig:screening}).}
\label{tab:c2-screening-cost}
\small
\setlength{\tabcolsep}{5pt}
\begin{tabularx}{\linewidth}{@{}Xrrrr@{}}
\toprule
Request stream & Requests & Direct & Lazy & Eager \\
\midrule
Repeated action & 1 & 9.24 & 9.36 & 36.83 \\
Repeated action & 8 & 73.12 & 9.90 & 38.25 \\
Repeated action & 32 & 293.07 & 12.25 & 42.56 \\
Cycling actions & 1 & 9.19 & 9.30 & 37.25 \\
Cycling actions & 8 & 72.55 & 33.68 & 38.42 \\
Cycling actions & 32 & 290.61 & 36.26 & 43.03 \\
\bottomrule
\end{tabularx}
\tablenote{The initial 48-call eligibility check is excluded from all timed methods. Each strategy is evaluated against matched certified-only requests; eager catalog construction has the additional information benefit of knowing unqueried action status, which is not valued in this benchmark. Six graph sets, three seeds, two request patterns.}
\end{table}

\bibliographystyle{unsrturl}
\bibliography{fpgai}

@inproceedings{finn2017,
  author    = {Umuroglu, Y. and Fraser, N. J. and Gambardella, G. and Blott, M. and Leong, P. H. W. and Jahre, M. and Vissers, K.},
  title     = {{FINN}: A Framework for Fast, Scalable Binarized Neural Network Inference},
  booktitle = {Proceedings of the 2017 ACM/SIGDA International Symposium on Field-Programmable Gate Arrays},
  pages     = {65--74},
  year      = {2017},
  doi       = {10.1145/3020078.3021744},
  publisher = {Association for Computing Machinery},
  address   = {New York, NY, USA}
}

@article{finnr2018,
  author    = {Blott, M. and Preu{\ss}er, T. B. and Fraser, N. J. and Gambardella, G. and O'Brien, K. and Umuroglu, Y. and Leeser, M. and Vissers, K.},
  title     = {{FINN-R}: An End-to-End Deep-Learning Framework for Fast Exploration of Quantized Neural Networks},
  journal   = {ACM Transactions on Reconfigurable Technology and Systems},
  volume    = {11},
  number    = {3},
  pages     = {16:1--16:23},
  year      = {2018},
  doi       = {10.1145/3242897}
}

@article{hls4ml2018,
  author    = {Duarte, J. and Han, S. and Harris, P. and Jindariani, S. and Kreinar, E. and Kreis, B. and Ngadiuba, J. and Pierini, M. and Rivera, R. and Tran, N. and Wu, Z.},
  title     = {Fast Inference of Deep Neural Networks in {FPGAs} for Particle Physics},
  journal   = {Journal of Instrumentation},
  volume    = {13},
  number    = {07},
  pages     = {P07027},
  year      = {2018},
  doi       = {10.1088/1748-0221/13/07/P07027}
}

@article{hls4mlcnn2021,
  author    = {Aarrestad, T. and others},
  title     = {Fast Convolutional Neural Networks on {FPGAs} with hls4ml},
  journal   = {Machine Learning: Science and Technology},
  volume    = {2},
  number    = {4},
  pages     = {045015},
  year      = {2021},
  doi       = {10.1088/2632-2153/ac0ea1}
}

@inproceedings{dnnweaver2016,
  author    = {Sharma, H. and Park, J. and Mahajan, D. and Amaro, E. and Kim, J. K. and Shao, C. and Mishra, A. and Esmaeilzadeh, H.},
  title     = {From High-Level Deep Neural Models to {FPGAs}},
  booktitle = {Proceedings of the 49th Annual IEEE/ACM International Symposium on Microarchitecture},
  pages     = {1--12},
  year      = {2016},
  doi       = {10.1109/MICRO.2016.7783720},
  publisher = {IEEE},
  address   = {Piscataway, NJ, USA}
}

@inproceedings{fpgaconvnet2016,
  author    = {Venieris, S. I. and Bouganis, C.-S.},
  title     = {{fpgaConvNet}: A Framework for Mapping Convolutional Neural Networks on {FPGAs}},
  booktitle = {Proceedings of the IEEE 24th Annual International Symposium on Field-Programmable Custom Computing Machines},
  pages     = {40--47},
  year      = {2016},
  doi       = {10.1109/FCCM.2016.22},
  publisher = {IEEE},
  address   = {Piscataway, NJ, USA}
}

@inproceedings{dnnbuilder2018,
  author    = {Zhang, X. and Wang, J. and Zhu, C. and Lin, Y. and Xiong, J. and Hwu, W.-M. and Chen, D.},
  title     = {{DNNBuilder}: An Automated Tool for Building High-Performance {DNN} Hardware Accelerators for {FPGAs}},
  booktitle = {Proceedings of the IEEE/ACM International Conference on Computer-Aided Design},
  pages     = {56:1--56:8},
  year      = {2018},
  doi       = {10.1145/3240765.3240801},
  publisher = {Association for Computing Machinery},
  address   = {New York, NY, USA}
}

@article{angeleye2018,
  author    = {Guo, K. and Sui, L. and Qiu, J. and Yu, J. and Wang, J. and Yao, S. and Han, S. and Wang, Y. and Yang, H.},
  title     = {{Angel-Eye}: A Complete Design Flow for Mapping {CNN} onto Embedded {FPGA}},
  journal   = {IEEE Transactions on Computer-Aided Design of Integrated Circuits and Systems},
  volume    = {37},
  number    = {1},
  pages     = {35--47},
  year      = {2018},
  doi       = {10.1109/TCAD.2017.2705069}
}

@inproceedings{dnnexplorer2020,
  author    = {Zhang, X. and Ye, H. and Wang, J. and Lin, Y. and Xiong, J. and Hwu, W.-M. and Chen, D.},
  title     = {{DNNExplorer}: A Framework for Modeling and Exploring a Novel Paradigm of {FPGA}-Based {DNN} Accelerator},
  booktitle = {Proceedings of the 39th IEEE/ACM International Conference on Computer-Aided Design},
  pages     = {61:1--61:9},
  year      = {2020},
  doi       = {10.1145/3400302.3415609},
  publisher = {Association for Computing Machinery},
  address   = {New York, NY, USA}
}

@inproceedings{autodnnchip2020,
  author    = {Xu, P. and Zhang, X. and Hao, C. and Zhao, Y. and Zhang, Y. and Wang, Y. and Li, C. and Guan, Z. and Chen, D. and Lin, Y.},
  title     = {{AutoDNNchip}: An Automated {DNN} Chip Predictor and Builder for Both {FPGAs} and {ASICs}},
  booktitle = {Proceedings of the 2020 ACM/SIGDA International Symposium on Field-Programmable Gate Arrays},
  pages     = {40--50},
  year      = {2020},
  doi       = {10.1145/3373087.3375306},
  publisher = {Association for Computing Machinery},
  address   = {New York, NY, USA}
}

@inproceedings{heterocl2019,
  author    = {Lai, Y.-H. and Chi, Y. and Hu, Y. and Wang, J. and Yu, C. H. and Zhou, Y. and Cong, J. and Zhang, Z.},
  title     = {{HeteroCL}: A Multi-Paradigm Programming Infrastructure for Software-Defined Reconfigurable Computing},
  booktitle = {Proceedings of the 2019 ACM/SIGDA International Symposium on Field-Programmable Gate Arrays},
  pages     = {242--251},
  year      = {2019},
  doi       = {10.1145/3289602.3293910},
  publisher = {Association for Computing Machinery},
  address   = {New York, NY, USA}
}

@inproceedings{spatial2018,
  author    = {Koeplinger, D. and Feldman, M. and Prabhakar, R. and Zhang, Y. and Hadjis, S. and Fiszel, R. and Zhao, T. and Nardi, L. and Pedram, A. and Kozyrakis, C. and Olukotun, K.},
  title     = {Spatial: A Language and Compiler for Application Accelerators},
  booktitle = {Proceedings of the 39th ACM SIGPLAN Conference on Programming Language Design and Implementation},
  pages     = {296--311},
  year      = {2018},
  doi       = {10.1145/3192366.3192379},
  publisher = {Association for Computing Machinery},
  address   = {New York, NY, USA}
}

@inproceedings{timeloop2019,
  author    = {Parashar, A. and others},
  title     = {Timeloop: A Systematic Approach to {DNN} Accelerator Evaluation},
  booktitle = {IEEE International Symposium on Performance Analysis of Systems and Software},
  pages     = {304--315},
  year      = {2019},
  doi       = {10.1109/ISPASS.2019.00042},
  publisher = {IEEE},
  address   = {Piscataway, NJ, USA}
}

@inproceedings{maestro2019,
  author    = {Kwon, H. and Chatarasi, P. and Pellauer, M. and Parashar, A. and Sarkar, V. and Krishna, T.},
  title     = {Understanding Reuse, Performance, and Hardware Cost of {DNN} Dataflow: A Data-Centric Approach},
  booktitle = {Proceedings of the 52nd Annual IEEE/ACM International Symposium on Microarchitecture},
  pages     = {754--768},
  year      = {2019},
  doi       = {10.1145/3352460.3358252},
  publisher = {Association for Computing Machinery},
  address   = {New York, NY, USA}
}

@inproceedings{pluto2008,
  author    = {Bondhugula, U. and Hartono, A. and Ramanujam, J. and Sadayappan, P.},
  title     = {A Practical Automatic Polyhedral Parallelizer and Locality Optimizer},
  booktitle = {Proceedings of the 29th ACM SIGPLAN Conference on Programming Language Design and Implementation},
  pages     = {101--113},
  year      = {2008},
  doi       = {10.1145/1375581.1375595},
  publisher = {Association for Computing Machinery},
  address   = {New York, NY, USA}
}

@inproceedings{autosa2021,
  author    = {Wang, J. and Guo, L. and Cong, J.},
  title     = {{AutoSA}: A Polyhedral Compiler for High-Performance Systolic Arrays on {FPGA}},
  booktitle = {Proceedings of the 2021 ACM/SIGDA International Symposium on Field-Programmable Gate Arrays},
  pages     = {93--104},
  year      = {2021},
  doi       = {10.1145/3431920.3439292},
  publisher = {Association for Computing Machinery},
  address   = {New York, NY, USA}
}

@inproceedings{halide2013,
  author    = {Ragan-Kelley, J. and Barnes, C. and Adams, A. and Paris, S. and Durand, F. and Amarasinghe, S.},
  title     = {Halide: A Language and Compiler for Optimizing Parallelism, Locality, and Recomputation in Image Processing Pipelines},
  booktitle = {Proceedings of the 34th ACM SIGPLAN Conference on Programming Language Design and Implementation},
  pages     = {519--530},
  year      = {2013},
  doi       = {10.1145/2491956.2462176},
  publisher = {Association for Computing Machinery},
  address   = {New York, NY, USA}
}

@inproceedings{tvm2018,
  author    = {Chen, T. and Moreau, T. and Jiang, Z. and Zheng, L. and Yan, E. and Shen, H. and Cowan, M. and Wang, L. and Hu, Y. and Ceze, L. and Guestrin, C. and Krishnamurthy, A.},
  title     = {{TVM}: An Automated End-to-End Optimizing Compiler for Deep Learning},
  booktitle = {Proceedings of the 13th USENIX Symposium on Operating Systems Design and Implementation},
  pages     = {578--594},
  year      = {2018},
  publisher = {USENIX Association},
  address   = {Berkeley, CA, USA}
}

@inproceedings{scalehls2022,
  author    = {Ye, H. and Hao, C. and Cheng, J. and Jeong, H. and Huang, J. and Neuendorffer, S. and Chen, D.},
  title     = {{ScaleHLS}: A New Scalable High-Level Synthesis Framework on Multi-Level Intermediate Representation},
  booktitle = {IEEE International Symposium on High-Performance Computer Architecture},
  pages     = {741--755},
  year      = {2022},
  doi       = {10.1109/HPCA53966.2022.00060},
  publisher = {IEEE},
  address   = {Piscataway, NJ, USA}
}

@inproceedings{hida2024,
  author    = {Ye, H. and Jun, H. and Chen, D.},
  title     = {{HIDA}: A Hierarchical Dataflow Compiler for High-Level Synthesis},
  booktitle = {Proceedings of the 29th ACM International Conference on Architectural Support for Programming Languages and Operating Systems, Volume 1},
  pages     = {215--230},
  year      = {2024},
  doi       = {10.1145/3617232.3624850},
  publisher = {Association for Computing Machinery},
  address   = {New York, NY, USA}
}

@inproceedings{mlir2021,
  author    = {Lattner, C. and Amini, M. and Bondhugula, U. and Cohen, A. and Davis, A. and Pienaar, J. and Riddle, R. and Shpeisman, T. and Vasilache, N. and Zinenko, O.},
  title     = {{MLIR}: Scaling Compiler Infrastructure for Domain Specific Computation},
  booktitle = {IEEE/ACM International Symposium on Code Generation and Optimization},
  pages     = {2--14},
  year      = {2021},
  doi       = {10.1109/CGO51591.2021.9370308},
  publisher = {IEEE},
  address   = {Piscataway, NJ, USA}
}

@inproceedings{calyx2021,
  author    = {Nigam, R. and Thomas, S. and Li, Z. and Sampson, A.},
  title     = {A Compiler Infrastructure for Accelerator Generators},
  booktitle = {Proceedings of the 26th ACM International Conference on Architectural Support for Programming Languages and Operating Systems},
  pages     = {804--817},
  year      = {2021},
  doi       = {10.1145/3445814.3446712},
  publisher = {Association for Computing Machinery},
  address   = {New York, NY, USA}
}

@article{lecun1998,
  author    = {LeCun, Y. and Bottou, L. and Bengio, Y. and Haffner, P.},
  title     = {Gradient-Based Learning Applied to Document Recognition},
  journal   = {Proceedings of the IEEE},
  volume    = {86},
  number    = {11},
  pages     = {2278--2324},
  year      = {1998},
  doi       = {10.1109/5.726791}
}

@article{allo2024,
  author    = {Chen, H. and Zhang, N. and Xiang, S. and Zeng, Z. and Dai, M. and Zhang, Z.},
  title     = {Allo: A Programming Model for Composable Accelerator Design},
  journal   = {Proceedings of the ACM on Programming Languages},
  volume    = {8},
  number    = {PLDI},
  pages     = {593--620},
  year      = {2024},
  doi       = {10.1145/3656401}
}

@inproceedings{dahlia2020,
  author    = {Nigam, R. and Atapattu, S. and Thomas, S. and Li, Z. and Bauer, T. and Ye, Y. and Koti, A. and Sampson, A. and Zhang, Z.},
  title     = {Predictable Accelerator Design with Time-Sensitive Affine Types},
  booktitle = {Proceedings of the 41st ACM SIGPLAN Conference on Programming Language Design and Implementation},
  pages     = {393--407},
  year      = {2020},
  doi       = {10.1145/3385412.3385974},
  publisher = {Association for Computing Machinery},
  address   = {New York, NY, USA}
}

@article{filament2023,
  author    = {Nigam, R. and {Azevedo de Amorim}, P. H. and Sampson, A.},
  title     = {Modular Hardware Design with Timeline Types},
  journal   = {Proceedings of the ACM on Programming Languages},
  volume    = {7},
  number    = {PLDI},
  pages     = {343--367},
  year      = {2023},
  doi       = {10.1145/3591234}
}

@inproceedings{streamtensor2025,
  author    = {Ye, H. and Chen, D.},
  title     = {{StreamTensor}: Make Tensors Stream in Dataflow Accelerators for {LLMs}},
  booktitle = {Proceedings of the 58th IEEE/ACM International Symposium on Microarchitecture},
  pages     = {201--216},
  year      = {2025},
  doi       = {10.1145/3725843.3762817},
  publisher = {Association for Computing Machinery},
  address   = {New York, NY, USA}
}

@inproceedings{codo2026,
  author    = {Zhang, W. and Wang, Y. and Zhang, X. and Zhang, C. and Feng, Y. and Hou, X. and Li, C. and Zhao, J. and Guo, M.},
  title     = {{CODO}: An Automated Compiler for Comprehensive Dataflow Optimization},
  booktitle = {Proceedings of the 53rd ACM/IEEE Annual International Symposium on Computer Architecture},
  pages     = {1--17},
  year      = {2026},
  note      = {arXiv:2604.12618},
  doi       = {10.1109/ISCA66397.2026.00018},
  publisher = {IEEE},
  address   = {Piscataway, NJ, USA}
}

@inproceedings{compilergym2022,
  author    = {Cummins, C. and others},
  title     = {{CompilerGym}: Robust, Performant Compiler Optimization Environments for {AI} Research},
  booktitle = {IEEE/ACM International Symposium on Code Generation and Optimization},
  pages     = {92--105},
  year      = {2022},
  doi       = {10.1109/CGO53902.2022.9741258},
  publisher = {IEEE},
  address   = {Piscataway, NJ, USA}
}

@inproceedings{stflow2026,
  author    = {Basalama, S. and Pouget, S. and Cong, J.},
  title     = {{ST-Flow}: A Hardware Compiler for Automating Spatial-Temporal Dataflow Acceleration},
  booktitle = {International Conference on Parallel Architectures and Compilation Techniques (PACT)},
  year      = {2026},
  note      = {Artifact: \url{https://github.com/UCLA-VAST/ST-Flow}, \href{https://doi.org/10.5281/zenodo.21881993}{\texttt{doi:10.5281/zenodo.21881993}}}
}

\end{document}